\documentclass[prd,reprint,amsmath,amssymb,aps]{revtex4-2}
\usepackage{dcolumn}
\usepackage{bbm}

\usepackage{tikz}
\usepackage{tikz-feynman}

\usepackage{graphicx}
\usepackage{color}
\usepackage{float}

\usepackage{dsfont}

\usepackage{bm}

\usepackage{enumitem}

\usepackage{physics}
\definecolor{TLink}{HTML}{23495C}
\definecolor{TLaccent}{HTML}{B56837}
\definecolor{TLgrey}{HTML}{A8AFB3}
\tikzset{
  tl picture/.style={x=0.55cm,y=0.55cm,baseline=(current bounding box.center)},
  tl strand/.style={draw=TLink,line width=0.9pt,line cap=round,line join=round},
  tl highlight/.style={tl strand,draw=TLaccent},
  tl box/.style={draw=TLgrey,line width=0.4pt},
  tl seam/.style={draw=TLgrey,densely dashed,line width=0.4pt},
  tl arrow/.style={-{Stealth[length=4pt]},draw=TLgrey,line width=0.7pt},
  tl label/.style={font=\small,inner sep=2pt},
  tl note/.style={font=\footnotesize,inner sep=2pt,text=TLink},
}
\newcommand{\TLdots}[2]{%
  \foreach \TLsite in {1,...,#1}{\fill[TLink] (\TLsite,#2) circle[radius=1.35pt];}}
\newcommand{\TLframe}[2]{%
  \draw[tl box] (0.5,0) rectangle ({#1+0.5},#2);
  \TLdots{#1}{0}\TLdots{#1}{#2}}
\newcommand{\TLseam}[2]{%
  \draw[white,line width=1pt] (0.5,#2) -- ({#1+0.5},#2);
  \draw[tl seam] (0.5,#2) -- ({#1+0.5},#2);\TLdots{#1}{#2}}
\newcommand{\TLlabels}[2]{%
  \foreach \TLsite in {1,...,#1}{%
    \node[tl note,above] at (\TLsite,#2) {$\TLsite$};
    \pgfmathtruncatemacro{\TLbottom}{2*#1+1-\TLsite}
    \node[tl note,below] at (\TLsite,0) {$\TLbottom$};}}
\newcommand{\TLdown}[4][tl strand]{%
  \draw[#1] (#2,#4) .. controls (#2,{#4-0.60}) and
    (#3,{#4-0.60}) .. (#3,#4);}
\newcommand{\TLup}[4][tl strand]{%
  \draw[#1] (#2,#4) .. controls (#2,{#4+0.60}) and
    (#3,{#4+0.60}) .. (#3,#4);}
\newcommand{\TLthrough}[4][tl strand]{%
  \draw[#1] (#2,#4) .. controls (#2,{0.65*#4}) and
    (#3,{0.35*#4}) .. (#3,0);}
\newcommand{\TLidentity}[2]{%
  \TLframe{#1}{#2}
  \foreach \TLsite in {1,...,#1}{\TLthrough{\TLsite}{\TLsite}{#2}}}
\newcommand{\TLgenerator}[3]{%
  \TLframe{#1}{#3}
  \pgfmathtruncatemacro{\TLnext}{#2+1}
  \TLdown{#2}{\TLnext}{#3}\TLup{#2}{\TLnext}{0}
  \foreach \TLsite in {1,...,#1}{%
    \ifnum\TLsite=#2\relax\else
      \ifnum\TLsite=\TLnext\relax\else
        \TLthrough{\TLsite}{\TLsite}{#3}
      \fi
    \fi}}
\newcommand{\TLlink}[4]{%
  \draw[tl box] (0.5,#4) -- ({#1+0.5},#4);
  \if\relax\detokenize{#2}\relax\else
    \foreach \TLa/\TLb in {#2}{\TLdown{\TLa}{\TLb}{#4}}
  \fi
  \if\relax\detokenize{#3}\relax\else
    \foreach \TLsite in {#3}{%
      \draw[tl strand] (\TLsite,#4) -- (\TLsite,{#4-1.05});
      \draw[draw=TLink,fill=white,line width=0.6pt]
        (\TLsite,{#4-1.05}) circle[radius=1.7pt];}
  \fi
  \TLdots{#1}{#4}}

\begin{document}
\title{Entanglement of Black Hole States in Quantum Spin Chains}

\author{Emil  Hedegaard$^a$, Charlotte Kristjansen$^a$,  and Konstantin Zarembo$^{a,b}$}
\affiliation{$^a$Niels Bohr Institute, Copenhagen University, Copenhagen, Denmark}
\affiliation{$^b$Nordita, KTH Royal Institute of Technology and Stockholm University,
Stockholm, Sweden}

\begin{abstract}
We investigate the complexity and thermal properties of the black hole state of the integrable
$SO(6)$ spin chain which encodes thermal one-point functions in holography. In particular, we prove that the state’s Rényi entropy has a phase transition as a function of the Rényi index where its
behavior changes from volume scaling to at most logarithmic scaling. We furthermore 
prove a lower bound on the average energy density of the state, and we calculate, in a saddle point approximation, the emptiness formation probability of the state in the infinite temperature ensemble. Finally, we study the Krylov complexity of the state. In a parallel line of investigation we 
carry out an analysis for the black hole state of the integrable $SU(2)$ spin chain and point out similarities and differences between the two cases. In both cases, where relevant, we compare the
results to results obtained in a chaotic version of the spin chain.

\end{abstract}

\maketitle
\section{Introduction \label{Introduction}}

Holography famously relates quantum features of strongly interacting systems to the geometry of space-time. A striking example is the correspondence between a thermal ensemble of quantum fields and a black hole in anti-de Sitter (AdS) space \cite{Witten:1998zw} which underlies many developments in thermal field theory and black-hole physics alike. The simplest probes in this context are one-point functions of local operators, forbidden in the vacuum by conformal symmetry but allowed in a thermal state. On the gravity side a non-zero expectation value is enabled by absorption of a string emitted by the operator by the black hole  \cite{Grinberg:2020fdj}. 

Most work on thermal correlators in holography deals with light operators dual to particles or fields in AdS, which obscures the stringy nature of the duality. One way to access the stringy regime is via long operators with many constituents which feature a string-like behavior even at weak coupling \cite{Berenstein:2002jq}. It is useful to identify such operators with states in a quantum spin chain thereby making contact with integrability and opening an avenue for the powerful  methods of the Bethe ansatz  \cite{Minahan:2002ve}. 

At finite temperature, however, integrability is broken. This is firmly established at strong coupling by observing that string motion in the AdS-Schwarzschild background is fully chaotic \cite{PandoZayas:2010xpn,Cubrovic:2019qee}. More recently, breakdown of integrability was reconfirmed at weak coupling by noticing that boundary states associated with thermal one-point functions are incompatible with higher conserved charges \cite{Kristjansen:2025xqo}. These boundary states, coined black-hole (BH) states in  \cite{Kristjansen:2025xqo}, have a number of remarkable features typically associated with quantum chaos, such as Krylov complexity, eigenstate thermalization and entanglement entropy. In this paper we explore these features in more depth.

The BH states are defined by splitting the spin chain sites into pairs, projecting each pair onto a singlet and summing over all possible pairings with equal weight  \cite{Kristjansen:2025xqo}. Alternatively, the BH states can be regarded as matrix-product states with matrix entries drawn at random from a Gaussian ensemble.  In the context of holography, random matrix-product states have appeared earlier \cite{Caetano:2022mus,Jung:2025rip}, in particular as boundary states for orientifold CFT which also break integrability  \cite{Caetano:2022mus}. The BH states are closely related to the rainbow states \cite{Ramirez:2015yfa,Sabadini:2026czj} and planar random-bond states \cite{Dasgupta:1980fjy,Refael:2004zz,Laflorencie:2005cbv,Refael_2009,Fagotti:2010cc} much studied in the condensed-matter literature and in connection to RNA folding~\cite{Lassig:2006RNA,RodriguezLaguna2016}.

One interesting feature of the BH states is their logarithmic dependence of the entanglement entropy on the subsystem length \cite{Kristjansen:2025xqo}. The logarithmic scaling of entanglement entropy is a hallmark of 2d CFTs, but can also arise in states lacking  conformal invariance, such as the random-bond states mentioned above and  the ground state of the coloured
Motzkin-Fredkin spin chain~\cite{Sugino:2018raf}. Conformal symmetry imposes much stronger constraints than just logarithmic scaling, restricting the dependence on the size of the interval to the arc length, with no contribution from higher harmonics, and fixing the functional form of the R\'enyi entropies for integer replica indices. These properties follow from the Calabrese-Cardy representation of the R\'enyi entropies in terms of a two-point function of twist operators \cite{Calabrese:2004eu}. With this in mind, we will extend the analysis of entanglement in the BH state to the R\'enyi entropies and entanglement spectrum \cite{Calabrese:2008iby}, which are also much better estimators of the central charge than von Neumann entropy studied in  \cite{Kristjansen:2025xqo}. As we shall see, the R\'enyi entropies feature a phase transition in the index. This behavior is not uncommon  and was observed  in many other systems 
\cite{Stephan:2010Renyi,Stephan:2011Renyi,Stephan:2011gy,Menon:2026Motzkin,Wang:2025Motzkin,Barghathi:2026Renyi} including the
aforementioned  Motzkin-Fredkin spin chain~\cite{Sugino:2018raf} and in some holographic models \cite{Belin:2013dva}.

\section{Field Theory Considerations \label{FieldTheory}}

Considering the thermal version of a quantum field theory introduces a novel scale, the temperature, $T$.  If the point of departure is a conformal quantum field theory, $T$ is the only scale, and correlation functions are strongly constrained in much the same way
as for a defect CFT~\cite{Cardy:1984bb}. E.g.\ for  one-point functions
\begin{equation}
\langle O_{\Delta}\rangle =b_{\cal O} T^{\Delta},
\end{equation}
where $\Delta$ is the conformal dimension of the operator ${\cal O}$.  The one-point functions constitute  the 
simplest measure of the departure from the conformal vacuum, they determine the short-distance
expansion of  the more general thermal correlators and  play an important  role in the thermal bootstrap program~\cite{Iliesiu:2018fao,Gobeil:2018fzy,Iliesiu:2018zlz,Alday:2020eua,Barrat:2025nvu}.
Furthermore, in the case where  the finite temperature conformal  field theory has a holographic dual the thermal correlators give access to information about the behaviour of bulk fields in the dual black brane background.

We shall consider precisely such a theory, namely \mbox{${\cal N}=4$} super Yang Mills theory.  This theory has the further virtue that it is integrable in the planar limit, meaning that the conformal single trace operators and the associated conformal dimensions can be 
identified with eigenstates and eigenvalues of an integrable spin chain~\cite{Minahan:2002ve,Beisert:2010jr}. 
Remarkably, integrability can survive the introduction of defects into the theory, either at all orders in the coupling constant, as in the case of the half-BPS domain 
wall~\cite{deLeeuw:2015hxa, Buhl-Mortensen:2015gfd,Buhl-Mortensen:2017ind,Gombor:2020kgu,Gombor:2020auk,Komatsu:2020sup,Gombor:2024iix}
or in certain restricted regions of parameter space, notably at tree level~\cite{DeLeeuw:2019ohp,Kristjansen:2023ysz,Gombor:2024api,Kristjansen:2024map,Holguin:2025bfe,Chalabi:2025nbg}. 
In the spin-chain formulation, the defect is represented  as a boundary state in the form of a matrix product state, and the one-point function of a conformal operator is 
encoded in the overlap between this boundary state and the spin-chain eigenstate representing the operator. 
When the boundary state is integrable, powerful algebraic methods become available for computing these overlaps in closed form~\cite{Gombor:2024iix,Gombor:2025wvu}.
  In the same way we wish to express the thermal
one-point function of a given operator as the overlap between a spin chain eigenstate and a boundary state encoding the thermal
background. We shall denote such a boundary state as a black hole state.  While we will thus make use of the integrability language to express the one-point functions we do not expect to be able to evaluate them by integrability techniques, due to 
the inherently chaotic dynamics of thermal field theories and black hole backgrounds. Certainly, understanding the interplay between integrability and chaos in this context is interesting.

As a first step  we will construct the boundary state which encodes at the leading perturbative order and in the large-$N$ limit
the thermal one-point functions of conformal single trace operators built from scalar fields, 
\begin{equation}\label{Hamilton}
 \mathcal{O}=\Psi ^{i_1\ldots i_L}\mathop{\mathrm{tr}}\Phi _{i_1}\ldots \Phi _{i_L}, 
\end{equation}
where $i_1,\ldots,i_L \in \{1,\ldots,6\}$. Here $\Psi^{i_1\ldots i_L}$ is a Bethe wave function of the integrable
$SO(6)$ spin chain with Hamiltonian 
\begin{equation} \label{HamSO6}
  H=\sum_{i}h_{i,i+1}, \hspace{0.5cm}h=2-2P+K,
\end{equation}  with $P$ and $K$ the permutation and  trace operators. This Hamiltonian arises as the one-loop mixing matrix for the operators at hand  \cite{Minahan:2002ve}, so only its eigenvectors are good conformal operators with definite scaling dimension.

In quantum field theory thermal averaging is implemented by Wick rotating to Euclidean time and compactifying the time
direction on a circle of circumference  $\beta=\frac{1}{T}$. This results in the following thermal propagator for scalar fields which are
periodic in the time direction
\begin{equation}
 D_\beta (x)=\frac{1}{4\pi ^2}\sum_{n=-\infty }^{+\infty }\frac{1}{\left(t+n\beta \right)^2+\mathbf{x}^2}.
\end{equation}
In ${\cal N}=4$ SYM only identical scalars can be contracted and computing the one-point function at leading perturbative order in the planar limit amounts to performing pairwise contractions between fields in such a way that the resulting Feynman diagram respects planarity and no fields are left uncontracted. For a one-point function, all fields are located at the same point in space time and the contractions result in $L/2$ non-intersecting loops (non-intersecting because of planarity, we are interested in the leading order in the large-$N$ expansion). All these loops are divergent. The divergences originate from the $T=0$ behaviour and we can isolate the thermal effects by subtracting off the $T=0$ part. The contribution from each loop is then
\begin{equation}
 \frac{1}{4\pi ^2}\sum_{n\neq 0}^{ }\frac{1}{n^2\beta^2}=\frac{1}{12\beta ^2}\,.
\end{equation}
The black hole state should implement the Wick contractions at the level of the spin chain. Hence, for a given spin chain 
eigenstate, it should for each single trace component count
the number of possible planar contractions of the fields, 
as all such contractions
contribute the same amount to the one-point function. This counting can be implemented by means of the following
Gaussian multi-matrix integral involving $N\times N$ Hermitian matrices
\begin{equation}
 {\rm BH}_{i_1\ldots i_L}=\lim_{N\rightarrow \infty }\int_{}^{}d\phi _i\,\,{\rm e}\,^{-\,\mathop{\mathrm{tr}}\phi _i\phi _i}\mathop{\mathrm{tr}}\phi _{i_1}\ldots \phi _{i_L}, \label{SO6BH}
\end{equation}
where $i \in \{1,\ldots, 6\}$. Our black hole state thus takes the form of a random matrix product state. This construction is not restricted to thermal field theory but arises universally from planar Wick contractions of Gaussian adjoint fields with the usual colour structure. The one-point function 
is then simply:
\begin{align}
 &\left\langle \mathcal{O}\right\rangle=\frac{1}{\sqrt{L}}\left(\frac{\pi T}{\sqrt{3}}\right)^L\frac{\left\langle {\rm BH} \right.\!\left| \Psi \right\rangle}{\left\langle \Psi \right.\!\left| \Psi \right\rangle^{\frac{1}{2}}}\, ,
 \\
 \nonumber
 &\left\langle {\rm BH} \right.\!\left| \Psi \right\rangle=
 {\rm BH}_{i_1\ldots i_L}\Psi^{i_1\ldots i_L}.
\end{align}
The factor in front 
takes into account
canonical normalization of the zero-temperature  two-point function while  allowing for arbitrary normalization of $\Psi$. It is understood that $L$ has to be even, otherwise the one-point function vanishes. 

We can also define the black-hole state as the sum of all non-crossing pairings taken with equal weights
\begin{equation}
    \ket{BH_L}=\sum_{\pi \in NC_2(L)}\ket{\pi},
\end{equation}
where $NC_2(L)$ is the set of non-crossing pairings of $L$ sites.
Each pairing represents a Wick contraction and projects the two spins on paired sites onto the singlet $\delta^{i j} \Phi_i \Phi_j$. This representation  suggests building the black hole states iteratively in the following manner: 
\begin{equation}
\left|{\rm BH}_L\right\rangle=\sum_{n=1}^{L/2}\sum_{i=1 }^{6}
\left|i \right\rangle
 \otimes\left|{\rm BH}_{2n-2}\right\rangle
 \otimes\left|i \right\rangle
 \otimes\left|{\rm BH}_{L-2n}\right\rangle.
\end{equation}

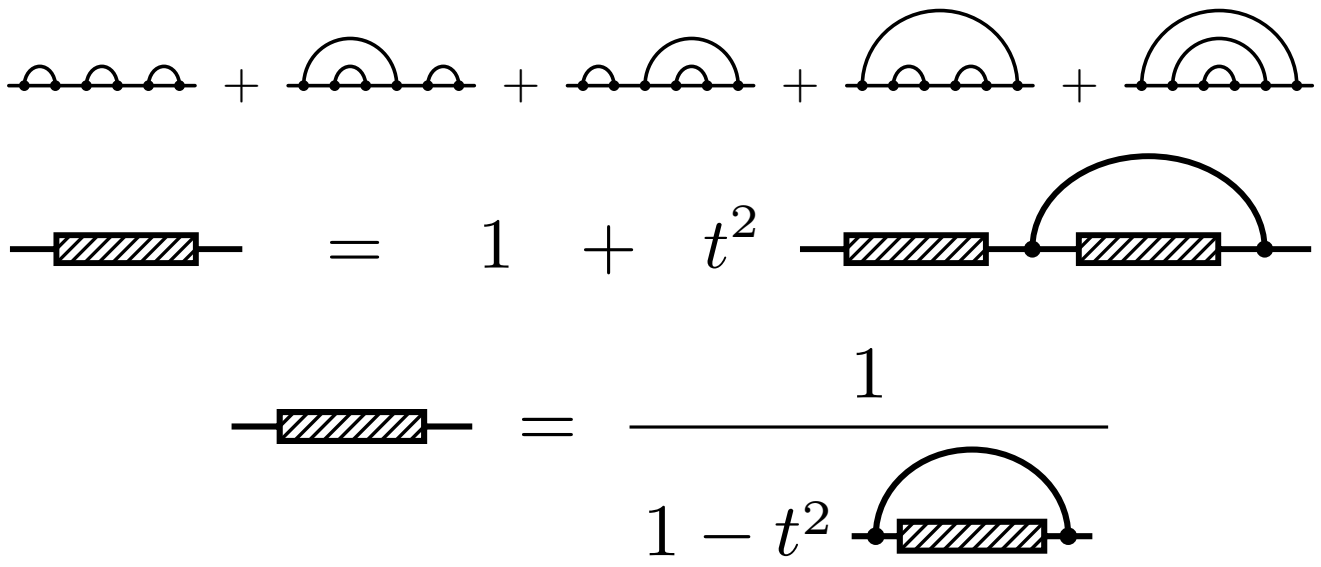
\begin{figure}[t]
  \centering
   \resizebox{\linewidth}{!}{
\begin{tikzpicture}[x=.62em,y=.62em,line width=.072em,line cap=round,
                     baseline=-.248em]
  \def\pairing#1#2{%
    \begin{scope}[shift={(#1,0)}]
      \draw (.5,0)--(6.5,0);
      \foreach \a/\b in {#2}
        \draw (\a,0) arc[start angle=180,end angle=0,
          x radius={.5*(\b-\a)},y radius={.45*(\b-\a)+.17}];
      \foreach \i in {1,...,6} \fill (\i,0) circle (.107em);
    \end{scope}%
  }
  \pairing{0}{1/2,3/4,5/6}
  \pairing{9}{1/4,2/3,5/6}
  \pairing{18}{1/2,3/6,4/5}
  \pairing{27}{1/6,2/3,4/5}
  \pairing{36}{1/6,2/5,3/4}
  \foreach \x in {8,17,26,35}
    \node[anchor=base,inner sep=0pt] at (\x,-.4) {$+$};
\end{tikzpicture}%
}
   \vskip 0.3cm
   \resizebox{\linewidth}{!}{
\begin{tikzpicture}[x=.63em,y=.63em,baseline=(eq.base),line width=.08em]
  \node[anchor=base] (eq) at (11.5,-.4) {$=\quad 1\mkern12mu + \mkern12mu t^2$};
  \foreach \x in {0,17,22} {
    \begin{scope}[shift={(\x,0)}]
      \draw (0,0)--(1,0) (4,0)--(5,0) (1,-.3) rectangle (4,.3);
      \clip (1,-.3) rectangle (4,.3);
      \foreach \i in {0,...,10}
        \draw[line width=.045em] ({.7+.3*\i},-.3)--++(.6,.6);
    \end{scope}
  }
  \draw (27,0)--(28,0) (22,0) arc (180:0:2.5 and 2);
  \fill (22,0) circle (.115em) (27,0) circle (.115em);
\end{tikzpicture}%
}
   \vskip 0.3cm
   \resizebox{0.7\linewidth}{!}{
\begingroup
\def\recblock#1{%
  \begin{tikzpicture}[x=.63em,y=.63em,baseline=-.25em,line width=.08em]
    \draw (0,0)--(1,0) (4,0)--(5,0) (1,-.3) rectangle (4,.3);
    \begin{scope}
      \clip (1,-.3) rectangle (4,.3);
      \foreach \i in {0,...,10}
        \draw[line width=.045em] ({.7+.3*\i},-.3)--++(.6,.6);
    \end{scope}
    #1
  \end{tikzpicture}%
}
\ensuremath{\displaystyle
  \recblock{} \;=\;
  \frac{1}{\,1-t^2\,\recblock{%
    \path (2.5,2.04); 
    \draw (.5,0) arc (180:0:2 and 1.8);
    \fill (.5,0) circle (.115em) (4.5,0) circle (.115em);
  }\,}
}%
\endgroup%
}
  \caption{\small Black hole state of length 6 (upper panel).
 Recursion relation defining the generating function of black-hole states (middle panel). Another form of recursion (lower panel).
         }
         \label{fig:recursion}
\end{figure}

It is instructive to reformulate the black hole states and their recursion relation in the language of tensor categories. The state is then a collection of arcs connecting $L$ points (an example is given in fig.~\ref{fig:recursion}). Each arc represents the Kronecker symbol, 
however we need not specify the algebraic form of the wavefunction.
The action of the operators in (\ref{Hamilton}),
the tensor product and the scalar product can all be defined abstractly in terms of arcs connecting an ordered set of points, with the convention that a closed loop produces a factor of $\delta=6$. This immediately generalizes the black hole states to $SO(\delta)$ with any $\delta$ which need not even be an integer.

The generating function of the black hole states belongs to
\begin{equation}
    \mathcal{H}=\bigoplus_{L-{\rm even}}\mathcal{H}_L,
\end{equation}
and satisfies the recursion relation in figure~\ref{fig:recursion}. The length-$L$ state is simply the coefficient of $t^L$. Three steps of iteration, for example, generate the graph in the upper panel. An equivalent form of the recursion relation is shown in the lower panel of fig.~\ref{fig:recursion}. 

We note that the singlets originating from planar contractions do not form a complete basis of singlet
states of the $SO(6)$ spin chain. First, there are non-planar contractions which give rise to states that are not expressible in
terms of planar singlets, and secondly one can form other types of singlets by evoking the epsilon-tensor with six indices.

By analogy one can define a black hole state in the much simpler integrable $SU(2)$ spin chain. As for $SO(6)$
one finds a singlet  in the direct product of two fundamental representations and a natural way to define a black hole state
for the $SU(2)$ case is as the sum over singlet states resulting from planar pairings of fundamental representations. In this case a two-site singlet is formed from two fundamentals $V^\alpha, V^\beta$ 
by means of the epsilon-symbol as $\varepsilon_{\alpha\beta} 
V^\alpha V^\beta$. The relation to thermal correlators in \mbox{${\cal N}=4$} SYM is then lost, but still the study of the $SU(2)$ black hole states
is interesting in its own right. We shall consider the anti-ferromagnetic $SU(2)$ spin chain defined by the Hamiltonian:
\begin{equation}
H=\sum_i {\bm \sigma}_i\cdot {\bm \sigma}_{i+1},
\end{equation}
because the anti-ferromagnetic interaction favors singlets.
In the $SU(2)$ case the set of planar contractions does constitute a complete basis of singlet states \cite{weyl1932valenztheorie} due to the following identity for
the $\varepsilon$-symbol \cite{rumer1932theorie}:
\begin{equation}
\varepsilon _{\alpha _1\alpha _2}\varepsilon _{\alpha _3\alpha _4}+\varepsilon _{\alpha _1\alpha _4}\varepsilon _{\alpha _2\alpha _3}=\varepsilon _{\alpha _1\alpha _3}\varepsilon _{\alpha _2\alpha _4}.
\end{equation}
The basis is constructed by the recursion relation in fig.~\ref{fig:recursion} with $+$ replaced by $\oplus$. Notice that in the $SU(2)$ case one needs to keep track of signs in manipulating the contractions because of anti-symmetry of the epsilon-tensor.

The $SU(2)$ Black Hole state can also be expressed as a random matrix product state, provided matrices have Grassmann-valued entries: 
\begin{equation}
 {\rm BH}^{\alpha_1\ldots \alpha_L}=
 \lim_{N\rightarrow \infty }
 \int_{}^{}d\Psi ^\uparrow \,d\Psi ^\downarrow\,
 \,{\rm e}\,^{-\mathop{\mathrm{tr}}\bar{\Psi }\Psi }
 \mathop{\mathrm{tr}}
 \Psi ^{\alpha _1}\ldots \Psi ^{\alpha _L}
\end{equation}
where
\begin{equation}
 \bar{\Psi }_\beta  =\Psi ^\alpha  \varepsilon _{\alpha \beta }.
\end{equation}
The fermionic nature of the matrices is mandated by the anti-symmetry of the epsilon-symbol.
The $SU(2)$ black hole state satisfies the same recursion relation in fig.~\ref{fig:recursion} with the sign-convention that the arc represents $\epsilon_{\alpha_\ell\alpha_{m}}$ for $\ell<m$.

\section{Complexity considerations}

As already mentioned we do not expect the $SO(6)$ black  hole state to be integrable and the same holds for its $SU(2)$ cousin. 
Indeed, it is easy to check by explicit computations that neither of these states constitute integrable boundary states. 
An integrable boundary state must be annihilated by
all parity-odd conserved charges of its parent  spin chain~\cite{Piroli:2017sei,Gombor:2020kgu}. The first non-trivial one is 
\begin{equation}
Q_3=i\sum_{i=1}^L \left[h_{i,i+1},h_{i+1,i+2}\right].
\end{equation}
It is straightforward to check that neither the $SU(2)$ nor the
$SO(6)$ black hole states are annihilated by $Q_3$~\cite{Kristjansen:2025xqo}.  Thus, being unable to handle the black hole states using tools of
integrability we shall study them instead using various complexity measures.

For perspective, we shall compare the properties of the $SO(6)$ black hole state to those of a related integrable
state, namely the valence bond state given by
\begin{equation}
|\text{VBS}_0 \rangle = |\text{VBS}_{\delta}\rangle +U |\text{VBS}_{\delta}\rangle, \label{VBSSO6}
\end{equation}
where 
\begin{equation}
\text{VBS}_{\delta}^{\,i_1\ldots i_L}=\delta^{i_1 i_2}\ldots\delta^{i_{L-1} i_L} \label{VBSSO6II},
\end{equation}
and where $U$ is the one-site translation operator. The integrability of this state was demonstrated in~\cite{DeLeeuw:2019ohp}.
Similarly, we shall contrast the $SU(2)$ black hole state with the following integrable valence bond state of total momentum $\pi$
\begin{equation}
|\text{VBS}_\pi \rangle = |\text{VBS}_{\epsilon}\rangle -U |\text{VBS}_{\epsilon}\rangle, \label{VBSSU2}
\end{equation}
where
\begin{equation}
\text{VBS}_{\epsilon}^{\,\alpha_1\ldots \alpha_L}=\epsilon^{\alpha_1 \alpha_2}\ldots\epsilon^{\alpha_{L-1} \alpha_L}. \label{VBSSU2II}
\end{equation}
This state was first shown to be integrable in~\cite{Pozsgay_2014}. As mentioned in the introduction, other simple types of planar $SU(2)$ singlet states have likewise been studied for their complexity properties. In this connection, let us also mention that 
the authors of~\cite{Caetano:2026jee} presented a simple modification of the boundary state of the 
orientifold set-up~\cite{Caetano:2022mus}  which turned the state into an integrable one. The modification 
consisted in replacing one of the matrices in the Gaussian weight factor of the 
matrix integral defining the wave function, analogous to the expression in eqn.\ (\ref{SO6BH}),
by its transpose and could be understood
as combining the orbifold projection with a charge conjugation of the fields. This
operation turned the boundary state into an integrable cross-cap state~\cite{Caetano:2021dbh,Gombor:2022deb,Ekman:2022kpx}.  
We can modify the wave functions defining our black hole states in the same way and turn
the corresponding boundary states into integrable states, but this operation does not
immediately have a neat translation to the field theory language. The $SU(2)$ black hole
state turns into one of the integrable cross-cap states studied in ~\cite{Ekman:2022kpx}, whereas the $SO(6)$ black hole state turns into one of the more general integrable cross-cap states treated in~\cite{Gombor:2022deb}.

In orientifolds, integrability is restored by combining space-time parity with charge conjugation.  
We may speculate by analogy that integrable boundary states would
arise upon twisting the thermal Gibbs ensemble by charge parity:
\begin{equation}\label{ChDen}
 \widetilde{\rho }=C\,{\rm e}\,^{-\beta H},
\end{equation}
and replacing the partition function by the corresponding Witten index. It would be very interesting to check this hypothesis.

\subsection{Entanglement entropy \label{EESU(2)}}
A quantum spin chain is a system for which the entanglement entropy  is a particularly relevant observable as its Hilbert space naturally  factorizes into a product of two (or more) subspaces,
\begin{equation}
{\cal H}={\cal H}_{A} \otimes {\cal H}_{B}.
\end{equation}
Specifically, at 
 the level of  basis states
 \begin{equation}
| i_1 i_2 \ldots i_L\rangle = | i_1 i_2 \ldots i_\ell\rangle \otimes |i_{\ell+1} \ldots i_L\rangle. \label{productbasis} \\
\end{equation}
Starting from a spin chain state $|\Psi\rangle$
with associated density matrix
\begin{equation} 
\rho= \frac{|\Psi\rangle \langle \Psi|}{\langle \Psi|\Psi\rangle},
\end{equation}
one defines the reduced density matrix $\rho_A$ as
\begin{equation}
\rho_A=\mbox{Tr}_{B}\, \rho,
\end{equation}
where the trace is over the Hilbert space ${\cal H}_B$.
From the reduced density matrix one obtains the von Neumann entropy
\begin{equation}
S(A)= -\mbox{Tr} \rho_A \log \rho_A,
\end{equation}
as well as the R\'{e}nyi entropies 
\begin{equation}
S_\alpha(A)= \frac{1}{1-\alpha} \log \mbox{Tr}  \rho_A^\alpha,
\end{equation}
where $\alpha>0, \alpha\neq 1$. Upon analytical continuation in $\alpha$ the R\'{e}nyi entropy reduces to the von Neumann entropy as
$\alpha\rightarrow 1$.

Expanding $|\Psi\rangle$ in an orthogonal product basis~(\ref{productbasis}) 
\begin{equation}
|\Psi\rangle=\sum_{a=1}^{d_A} \,\sum_{b=1}^{d_B} \psi_{ab} \,|a\rangle_A \otimes |b\rangle_B,
\end{equation}
where $d_A$ and $d_B$ are the dimensions of the Hilbert spaces ${\cal H}_A$ and ${\cal H}_B$. We can express the reduced density matrix as
\begin{equation}
\rho_A =\frac{\psi \psi^{\dagger}}{\mbox{Tr}(\psi \psi^\dagger)},
\end{equation}
with 
\begin{equation}
\mbox{Tr} \rho_A=\sum_{i=1}^{d_A} \lambda_i=1,
\end{equation}
where $\lambda_i \geq 0$ are the eigenvalues of 
$\psi \psi^\dagger / \mbox{Tr}(\psi\psi^\dagger )$. For the $SO(6)$ spin chain the maximum value
of the entropy would be attained for a state with all $\lambda_i$  identical giving  $S_{\text{max}}(\ell)= \ell \log(6)$, and 
similarly for an $SU(2)$ spin chain state the maximal value would be $\ell \log (2)$.
Let us note that in general we can get the non-zero $\lambda_i$'s by a singular value (Schmidt) decomposition of $\psi_{ab}$, i.e. we can write
\begin{equation}
|\Psi\rangle=\sum_{\alpha=1}^{r} \, \sqrt{\lambda_\alpha}  \,| \alpha\rangle_A \otimes |\alpha\rangle_B,
\end{equation}
where $r$ is the rank of the matrix $\psi_{ab}$ and $|\alpha\rangle_A$ and $|\alpha\rangle_B$ are orthonormal Schmidt bases. In particular, we 
note that one can find the maximal eigenvalue
of the reduced density matrix as follows, see e.g.~\cite{Wei:2003qfk}
\begin{equation}\label{maximizing}
\lambda_{max}(\rho_A)= \max_{||a||=||b||=1}\frac{|\langle a\otimes  b |\Psi\rangle|^2}{\langle \Psi|\Psi\rangle},
\end{equation}
for states $|a\rangle$ in ${\cal H}_A$ and $|b\rangle $ in ${\cal H}_B$.
Generally, the entanglement entropy is bounded by $\log r$. In the case of a matrix product state, i.e.
\begin{equation}
|\mbox{MPS}\rangle= 
\mbox{Tr} (A^{i_1}\ldots A^{i_L}) |i_1i_2\ldots i_L\rangle,
\end{equation}
we have the decomposition
\begin{eqnarray}
| \Psi\rangle  &=&\sum_{\delta,\gamma=1}^{d_b} (A^{i_1}\ldots A^{i_\ell})^\gamma_{\, \,\,\delta} \,
(A^{i_{\ell+1}}\ldots A^{i_L})^\delta_{ \,\,\,\gamma} \\
&& |i_1\ldots i_{\ell}\rangle \otimes  | i_{\ell+1}\ldots i_L\rangle,
\end{eqnarray}
where $d_b$ is the bond dimension. This means
that the entanglement entropy is bounded  independently of the volume as
\begin{equation}
S(\ell) \leq 2\log d_b.
\end{equation}

We remark that the black hole state is a random matrix product state with the bond dimension considered 
in the limit $d_b\rightarrow \infty$.  Thus, we do not have a similar bound on its entanglement entropy. Nevertheless, we
could still have a bounded entropy which would correspond to
an area law for our one-dimensional system. Another possibility
is a logarithmic scaling of the entropy with the sub-system size. 
This type of scaling is characteristic of the ground state of
a two-dimensional CFT where one has the following relation~\cite{Calabrese:2004eu}
\begin{equation}
S_\alpha(\ell,L)=\frac{c}{6}\left(1+\frac{1}{\alpha}\right) \log \left( \frac{L}{\pi} \sin \frac{\pi \ell}{L} \label{eescaling}
\right) +c_\alpha',
\end{equation}
with $c$ the central charge and $c_\alpha'$  a non-universal constant. 
This scaling behaviour was earlier explicitly demonstrated
for the ground state of the critical Heisenberg XXX$_{1/2}$ chain~\cite{Latorre:2003kg,Korepin:2004zz,Affleck:1986bv}, which
corresponds to a central charge $c=1$. However, logarithmic scaling
does not necessarily imply an underlying CFT. There are numerous examples where one
observes logarithmic scaling for non-conformal systems 
~\cite{Popkov:2004dfg,Refael:2004zz,Fagotti:2010ct,Ares:2015ipa,Rodriguez-Laguna:2016dia,Sugino:2018raf,Ares:2018tkf}.
Yet another option is a 
linear scaling of the entanglement entropy with $\ell$, known
as a volume law. We shall see that in our case the asymptotic behaviour of the entanglement entropy depends on the index 
$\alpha$ with a phase transition from linear (volume) scaling to at most logarithmic scaling at a critical value, $\alpha_c$, of the parameter $\alpha$. Exactly at the critical point the scaling seems to be neither linear, nor logarithmic. 

\subsection{Krylov complexity}

The notion of Krylov complexity provides a means of 
quantifying the spreading of a quantum state or an 
operator under Hamiltonian evolution
~\cite{Parker:2018yvk,Balasubramanian:2022tpr}.
For recent comprehensive reviews of the subject and 
its various applications we refer to
~\cite{Nandy:2024evd,Rabinovici:2025otw,Jeong:2026gdc}.
In the case of states, the measure is also referred to 
as spread complexity and is sensitive to the choice 
of initial state as well as to the Hamiltonian governing 
its evolution
~\cite{Rabinovici:2022beu,Avdoshkin:2022xuw,
Scialchi:2023bmw,Erdmenger:2023wjg,Camargo:2024deu,Craps:2024suj,
Rabinovici:2025otw,Balasubramanian:2025xkj}.
Our aim is to characterize the black hole state
from this perspective, and in particular contrasting it with its integrable
valence bond state relative.
Several concrete realizations of spread complexity within 
the framework of holography have recently emerged. 
In particular, spread complexity has been related to the 
length of two-sided wormholes and the late-time saturation 
of their size~\cite{Rabinovici:2023yex,Balasubramanian:2024lqk,
Heller:2024ldz}.
Furthermore, its growth rate has been identified with 
the proper radial momentum of infalling bulk particles 
in certain holographic settings~\cite{Caputa:2024sux}.
This relation has subsequently been explored in the 
context of holographic quantum quenches
~\cite{Caputa:2025quenches} and extended string-theory 
probes~\cite{Chatzis:2026ekd}.
Spread complexity has also been studied for coherent 
states relevant to the semi-classical limit of integrable 
AdS/CFT models~\cite{Das:2024tnw}, and a prescription 
for extracting holographic Krylov complexity from string 
motion in AdS has been proposed
~\cite{Fatemiabhari:2025cyy}.

The basic idea behind the construction is to identify 
the subspace of the Hilbert space accessible to a given 
initial state $|\psi_0\rangle$ under Hamiltonian evolution.
Successive applications of the Hamiltonian generate 
the Krylov subspace of order $K$,
\begin{equation}
{\cal K}_K =
\mathrm{span}\left\{
|\psi_0\rangle,H|\psi_0\rangle,
H^2|\psi_0\rangle,\ldots,H^{K-1}|\psi_0\rangle
\right\}.
\end{equation}
By means of the Lanczos algorithm one constructs an 
orthonormal basis 
$\{|\psi_0\rangle,|\psi_1\rangle,\ldots,
|\psi_{K-1}\rangle\}$ for this space, in which the 
Hamiltonian acquires a tridiagonal form,
\begin{equation}
H=\begin{pmatrix}
a_0 & b_1 & & & \\
b_1 & a_1 & b_2 & & \\
& b_2 & a_2 & \ddots & \\
& & \ddots & \ddots & b_{K-1}\\
& & & b_{K-1} & a_{K-1}
\end{pmatrix},
\end{equation}
where $a_n$ and $b_n$ are the Lanczos coefficients.

In the Krylov basis the dynamics can thus be viewed 
as that of a particle propagating along an auxiliary 
one-dimensional chain, with on-site potentials $a_n$ 
and hopping amplitudes $b_n$.
Writing the time-evolved state as
\begin{equation}
|\psi(t)\rangle =
\sum_{n=0}^{K-1}\psi_n(t)|\psi_n\rangle,
\end{equation}
the Schr\"{o}dinger equation takes the form of a 
nearest-neighbour evolution equation,
\begin{equation}
i\frac{\partial}{\partial t}\psi_n(t)
=b_n\psi_{n-1}(t)+a_n\psi_n(t)
+b_{n+1}\psi_{n+1}(t),
\end{equation}
supplemented by the boundary conditions
$\psi_{-1}(t)=\psi_K(t)=0$.
Initially, the wave function is localized at the first 
site of the Krylov chain, i.e.
\begin{equation}
\psi_n(0)=\delta_{n,0}.
\end{equation}

The extent to which the wave function spreads away 
from its initial position is quantified by the 
expectation value of the Krylov position operator
\begin{equation}
\hat{n}=\sum_{n=0}^{K-1}
n|\psi_n\rangle\langle\psi_n|.
\end{equation}
This leads to the following definition of the spread 
complexity,
\begin{equation}
C_K(t)=\langle\psi(t)|\hat{n}|\psi(t)\rangle
=\sum_{n=0}^{K-1}n|\psi_n(t)|^2.
\end{equation}
For a more general formulation we refer to
~\cite{Balasubramanian:2022tpr}.
In addition to the complexity itself, it is useful 
to consider its cumulative time average,
\begin{equation}
\overline{C_K}(t)=\frac{1}{t}
\int_0^t C_K(s)\,ds,
\end{equation}
which suppresses short-time-scale oscillations and 
facilitates the comparison of the overall behaviour 
of the complexity for different initial states and 
Hamiltonians.

\section{Thermal properties}

In order to analyse the thermal properties of our black hole states we will
investigate to what extent expectation values of local observables in these
states reproduce those of the infinite-temperature ensemble. 
This analysis is inspired by the eigenstate thermalization
hypothesis (ETH)~\cite{Rigol:2012yjf,DAlessio:2015qtq,
Alishahiha:2025rdg,rigol2008thermalization}, according to
which the diagonal matrix elements of a local observable
$A$ in the energy eigenbasis take the form
\begin{equation}
  \langle n|A|n\rangle
  = \mathcal{A}(E_n/L)
  + \mathcal{O}({\rm e}^{-S(E_n)/2}),
\end{equation}
where $\mathcal{A}$ is a smooth function of the energy
density and $S(E)$ denotes the thermodynamic entropy.
Averaging over the energy eigenstates within a narrow
energy window around $E$, one can thus identify
$\mathcal{A}(E/L)$ with the microcanonical expectation
value,
\begin{equation}
  \langle A\rangle_{\mathrm{micro},E}
  = \frac{1}{\mathcal{N}_E}
  \sum_{|E_n-E|\leq\delta E}
  \langle n|A|n\rangle
  \simeq \mathcal{A}(E/L),
\end{equation}
where $\mathcal{N}_E$ denotes the number of eigenstates
within the energy window.

Expanding the time average of a local observable
in a state $|\Psi\rangle$ in the Hamiltonian eigenbasis: 
\begin{align}\label{diag-ens}
  \overline{\langle\Psi|A(t)|\Psi\rangle}
  = &\sum_n |\langle n|\Psi\rangle|^2
  \langle n|A|n\rangle
  \nonumber
  \\
  & +\sum_{n\neq m}
  \langle \Psi|m\rangle
  \left\langle m\right| A\left|n\right\rangle
  \langle n|\Psi\rangle
  \overline{\,{\rm e}\,^{i(E_m-E_n)t}},
\end{align}
we see that
the second oscillating term averages to zero for $E_n\neq E_m$.
Assuming a non-degenerate energy spectrum in the relevant
symmetry sector, the long-time average can be expressed in terms of the
diagonal ensemble:
\begin{align}\label{diag-ens}
  \overline{\langle\Psi|A(t)|\Psi\rangle}
  = \sum_n |\langle n|\Psi\rangle|^2
  \langle n|A|n\rangle.
\end{align}

If the initial state has a sufficiently narrow energy-density
distribution, ETH thus implies that
\begin{equation}
  \overline{\langle\Psi|A(t)|\Psi\rangle}
  \simeq \mathcal{A}(E_\Psi/L)
  \simeq \langle A\rangle_{\mathrm{micro},E_\Psi},
\end{equation}
where $E_\Psi=\langle\Psi|H|\Psi\rangle$.
Assuming equivalence of the microcanonical and canonical
ensembles in the thermodynamic limit, one consequently
expects
\begin{equation}
  \overline{\langle\Psi|A(t)|\Psi\rangle}
  \simeq \mathop{\mathrm{tr}}\rho A,
  \qquad
  \rho=\frac{1}{Z}\,{\rm e}^{-\beta H}.
\end{equation}

We notice that we can associate a temperature to the black hole state --- and we shall later do so --- by evaluating the average energy density per site of the state. The temperature determined in this way
is relatively large and we will compare expectation values in the diagonal ensemble of the black hole state with averages at strictly infinite temperature. We should remark however that for integrable systems the standard Gibbs distribution is not expected to
occur  since the energy alone does not suffice to characterize the stationary state. Instead, the presence of an extensive set of conserved charges imposes additional constraints, and the usual thermal ensemble is replaced by a generalized Gibbs ensemble.

The infinite-temperature density matrix is just the unit operator, but the black hole state is a singlet and we will define the infinite-temperature density matrix as  the  projector onto the singlet states.
For a generic spin chain with spins in the representation $\mathcal{R}$ of a group $G$  singlets can be selected by averaging 
over the  group manifold with the Haar measure:
\begin{equation}
 \rho =\int_{G}^{}dg\,g\otimes\ldots \otimes g,
\end{equation}
where each element of the tensor product is a group element in the representation $\mathcal{R}$ acting on the $\ell$-th site of the spin chain. The partition function of the infinite-temperature ensemble  simply counts the number of singlet states:
\begin{equation}
 Z=\mathop{\mathrm{tr}}\rho = \#_{\rm singlets}=\int_{G}^{}dg\,\left(\mathop{\mathrm{tr}}{}_{\mathcal{R}}g\right)^L.
\end{equation}
The observable we will consider is the emptiness formation probability (EFP)~\cite{Korepin:1994ui}:
\begin{equation}
 P(n)=\prod_{\ell=1}^{n}\Pi _\ell,
\end{equation}
where $\Pi_\ell $ projects the spin on the $\ell$'th site onto the highest weight of the representation $\mathcal{R}$:
\begin{equation}
 \Pi =\left|{\rm h}\right\rangle\left\langle {\rm h}\right|.
\end{equation}
In the infinite-temperature ensemble, the average EFP can be represented by a group integral:
\begin{equation}\label{groupInt-EFT}
 \left\langle P(n)\right\rangle=\frac{1}{Z}\int_{G}^{}dg\,
 \left(g_{{\rm hh}}\right)^n
 \left(\mathop{\mathrm{tr}}{}_{\mathcal{R}}g\right)^{L-n},
\end{equation}
where $g_{\rm hh}=\left\langle {\rm h}\right|g\left|{\rm h}\right\rangle$.

As a further probe of the thermalization properties of the black hole state, we will compute the spin–spin correlation function both at time zero and after time averaging, and we will compare the results with the corresponding thermal expectation values at infinite temperature and at the temperature inferred from the energy density of the black hole state.

\section{The $SO(6)$ black hole \label{SO(6)BH}}

\subsection{Entanglement entropy
\label{EESO6}}  
\begin{figure}[t]
\centerline{\includegraphics[width=8cm]{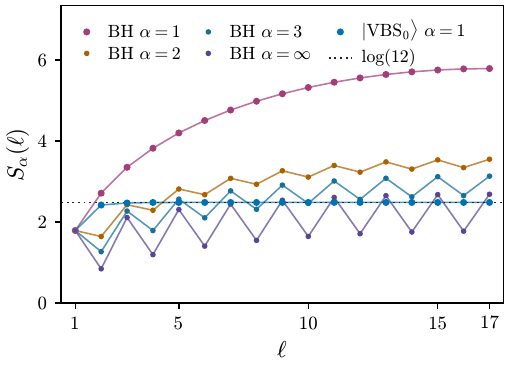}}
\caption{\label{fig:EEfitSO6} \small The R\'{e}nyi entropies as a function of $\ell$ for the 
black hole state of  the $SO(6)$ spin chain as well as the von Neumann entropy for the integrable state $|\text{VBS}_0\rangle$ 
in eqn.~(\ref{VBSSO6}) for $L=34$. For the latter we also show the infinite-$L$ limit of $\log 12$.}
\end{figure}

We have computed the R\'{e}nyi entropies for respectively the $SO(6)$  black hole state and the von Neumann entropy for its integrable
cousin defined in eqns.~(\ref{VBSSO6}) and~(\ref{VBSSO6II}) for $L=34$ and present the results in figure~\ref{fig:EEfitSO6}.  We remark that the entanglement entropy of the integrable state $|\text{VBS}_0\rangle$ in eqn.~(\ref{VBSSO6}) saturates at the value $\log(12)=\log6 + \log 2$. 
This fact can be demonstrated analytically.
This state is the sum of two states 
for which the entanglement entropy depends on the parity of the
sub-system size. More precisely, let us consider first the  state \label{log2} where the sites are paired
as $(12)(34)\ldots (L-1 L)$ and let us cut out $\ell$ sites starting the  cut between site $L$ and site $1$. Each cut bond
contributes a $\log 6$ to the entanglement entropy and we find \label{VBSentropy}
\begin{equation}
|\text{VBS}\rangle: \hspace{0.5cm} S^1(\ell)= \begin{cases}  0, & \ell \text{ even,} \\ \log 6, &\ell \text{ odd,} 
\end{cases} 
\end{equation}
For the one site translated version with the pairing $(23)(45)\ldots (L \,1)$, starting the cut at the same location we get
\begin{equation}
U|\text{VBS}\rangle: \hspace{0.5cm} S^2(\ell)= \begin{cases}  2 \log 6, & \ell \text{ even,} \\ \log 6, &\ell \text{ odd.} 
\end{cases} 
\end{equation}
as in this case we always cut the bond $(L\,1)$.
In the thermodynamic limit the two states become orthogonal (as the overlap between them is $6^{1-L/2}$ relative to the norm of each)
and the density matrix becomes the direct sum of  two
density matrices,  i.e.
\begin{equation}
\rho= \frac{1}{2} \,\rho_1 (\ell) \oplus \frac{1}{2}\,\rho_2(\ell),
\end{equation}
with 
\begin{equation}
\mbox{Tr} \rho_1(\ell)=\mbox{Tr} \rho_2(\ell)=1, \label{norm}
\end{equation}
and
\begin{equation}
S^i(\ell)= -\mbox{Tr}\, \rho_i(\ell)\log \rho_i(\ell), \hspace{0.5cm}i=1,2.
\end{equation}
Computing the entanglement entropy of the combined system we obtain
\begin{eqnarray}
S(\ell)&=& -\mbox{Tr} \rho(\ell) \log \rho(\ell) \nonumber\\
&=&
-\frac{1}{2} \mbox{Tr} (\rho_1  \oplus \,\rho_2) \log (\rho_1  \oplus \,\rho_2)+\log 2 \nonumber\\
&=& \frac{1}{2}S^1(\ell)+\frac{1}{2} S^2(\ell)+\log 2, \nonumber \\
&=&\log 6+ \log 2,
\end{eqnarray}
where in the derivation we made use of the relation~(\ref{norm}).

The entropy of the black hole state clearly has a very different
scaling behavior. It is tempting to try to fit the curve to the
Cardy-Calabrese formula and this actually gives a reasonable 
fit but as we shall see the situation is more subtle. 

\begin{figure}[t]
\centerline{\includegraphics[width=8cm]{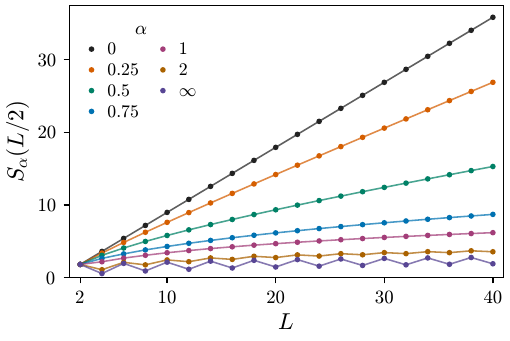}}
\caption{\label{fig:highera} \small The half-chain Rényi entropy as a function of $L$ for the 
black hole state of the $SO(6)$ spin chain for various values of $\alpha$.}
\end{figure}

 In figure~\ref{fig:highera} we show the half-chain entropies, i.e.\ \mbox{$S_\alpha(\ell)$ } for $\ell=L/2$
of the black hole state for various values of $\alpha$.  The 
figure points towards a volume law scaling for small values of $\alpha$ and a sublinear scaling for larger values of $\alpha$.
Indeed, it is possible to prove that the R\'{e}nyi entropy scales
with the volume, i.e.\ the length, $\ell$, 
for $\alpha$ less than a certain value $\alpha^*$ whereas the R\'{e}nyi entropy grows at most logarithmically with $\ell$ for $\alpha> 1$.
Later, in figure~\ref{spectrumfit} we 
will compare features of the eigenvalue distribution of the half-chain reduced density matrix for the $SO(6)$ black hole with that of the $SU(2)$ black hole.
The occurrence of a phase transition in the R\'{e}nyi entropy is reminiscent of the situation encountered for coloured Fredkin and Motzkin spin chains~\cite{Sugino:2018raf,Wang:2025Motzkin}, which have a phase transition in the R\'{e}nyi entropy at $\alpha=\alpha_c=1$
where the scaling changes from a volume law to logarithmic 
behaviour. Exactly at the critical point the entropy scales as $\sqrt{\ell}$. In the present case we have not been able to determine the
critical value of $\alpha$ or the precise scaling behaviour at that
point. The numeric calculations suggest $\alpha_c \in [0.7, 1]$.

In order to prove the above mentioned statements about the scaling of the R\'{e}nyi entropy as a function of $\alpha$ it
is convenient to introduce a graphical representation of the various terms which contribute to the reduced density matrix. For simplicity we shall limit ourselves to considering the half chain entropy, i.e. $\ell=\frac{L}{2}$.  In this case we cut the spin chain state at its midpoint and represent the result of this cutting (for a sample state) in the following way 
\\
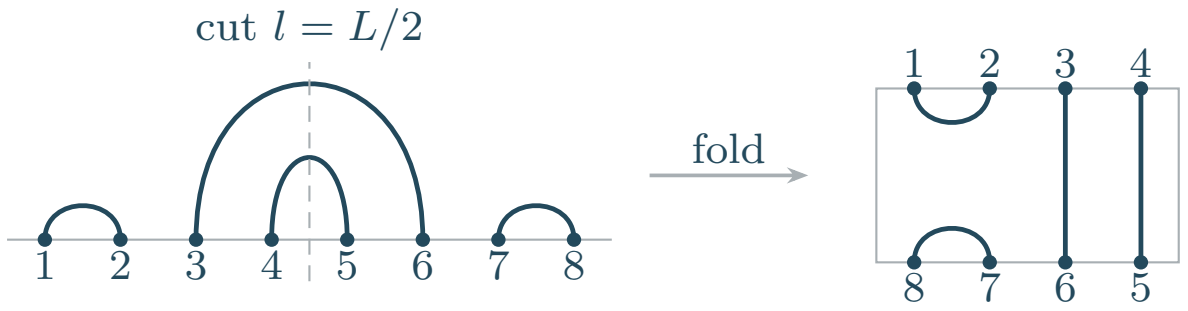
\begin{figure}[H]
  \begin{tikzpicture}[tl picture,x=0.50cm,y=0.50cm]
    \draw[tl box] (0.5,0) -- (8.5,0);\TLdots{8}{0}
    \TLup{1}{2}{0}\TLup{7}{8}{0}
    \draw[tl strand] (4,0) .. controls (4,1.45) and (5,1.45) .. (5,0);
    \draw[tl strand] (3,0) .. controls (3,2.75) and (6,2.75) .. (6,0);
    \foreach \TLsite in {1,...,8}{\node[tl note,below] at (\TLsite,0) {$\TLsite$};}
    \draw[tl seam] (4.5,-0.55) -- (4.5,2.35);
    \node[tl note,above] at (4.5,2.35) {cut $l=L/2$};
    \node[tl label] at (2.3,-0.95) {};
    \node[tl label] at (6.7,-0.95) {};
    \node[tl label] at (4.5,-1.65) {};
    \draw[tl arrow] (9.0,0.85) -- (11.1,0.85)
      node[tl note,midway,above] {fold};
    \begin{scope}[shift={(11.5,-0.3)}]
      \TLframe{4}{2.3}
      \TLdown{1}{2}{2.3}\TLup{1}{2}{0}
      \TLthrough{3}{3}{2.3}\TLthrough[tl strand]{4}{4}{2.3}
      \TLlabels{4}{2.3}
      \node[tl note,anchor=west] at (4.8,2.3) {};
      \node[tl note,anchor=west] at (4.8,0) {};
      \node[tl label] at (2.5,-1.35) {};
    \end{scope}
  \end{tikzpicture} \\
\caption{Folding a non-crossing pairing at the half-chain cut.}
  \label{fig:folded-pairing}
\end{figure}

\noindent
In this representation we can view  the upper part of the 
right diagram, $D$ as an incoming state $|a\rangle$ and the lower part of the diagram as  an outgoing state $\langle b |$. The upper indices are to be viewed as incoming indices of the density
matrix whereas lower indices are to be traced over. The tracing over the internal indices can be represented by the multiplication 
of two diagrams of the above type or composition of the 
corresponding operators $D_1 \circ D_2$ \\
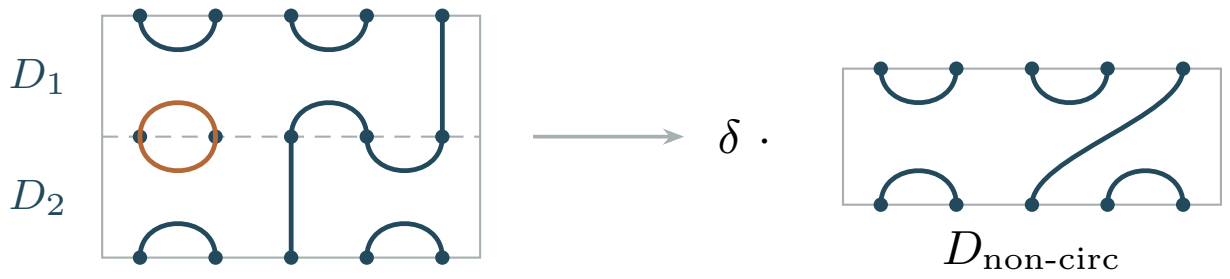
\begin{figure}[H]
\begin{tikzpicture}[tl picture,x=0.50cm,y=0.50cm]
    \TLframe{5}{3.2}
    \draw[tl seam] (0.5,1.6) -- (5.5,1.6);\TLdots{5}{1.6}
    \TLdown{1}{2}{3.2}\TLdown{3}{4}{3.2}
    \TLup[tl highlight]{1}{2}{1.6}\TLup{3}{4}{1.6}
    \draw[tl strand] (5,3.2) -- (5,1.6);
    \TLdown[tl highlight]{1}{2}{1.6}\TLdown{4}{5}{1.6}
    \TLup{1}{2}{0}\TLup{4}{5}{0}
    \draw[tl strand] (3,1.6) -- (3,0);
    \node[tl note,anchor=east] at (0.2,2.4) {$D_1$};
    \node[tl note,anchor=east] at (0.2,0.8) {$D_2$};
    \draw[tl arrow] (6.2,1.6) -- (8.2,1.6)
      node[tl note,midway,above] {};
    \node[tl label] at (9.0,1.6) {$\delta\ \cdot$};
    \begin{scope}[shift={(9.8,0.7)}]
      \TLframe{5}{1.8}
      \TLdown{1}{2}{1.8}\TLdown{3}{4}{1.8}
      \TLup{1}{2}{0}\TLup{4}{5}{0}\TLthrough{5}{3}{1.8}
      \node[tl label] at (3,-0.6) {$D_{\mathrm{non\text{-}circ}}$};
    \end{scope}
  \end{tikzpicture} \\
 \caption{Composing two foldings to form the reduced density matrix. \label{fig:composing}} 
 \end{figure}
\noindent
with $\delta=6$. The graphical multiplication rules implied
by the tracing procedure are exactly the multiplication rules which characterize a Temperley-Lieb algebra, see 
e.g.~\cite{Abramsky:2009cgg,DiFrancesco:1996zq,morrison2015formulajoneswenzlprojections,ridout2014standard}. We shall
discuss this aspect in more detail in Appendix~\ref{sec:implementation}, where
we also explain how the representation theory of Temperley-Lieb algebras proves extremely useful when developing a
numerical algorithm for determining the eigenvalues of the density matrix. Here we shall instead present a purely combinatorial argument which shows that the R\'{e}nyi entropy 
obeys a volume law for small $\alpha$. To do so we will simply
exploit the trivial relation
\begin{equation}
S_{\alpha}=\frac{1}{1-\alpha} \log\, \mbox{Tr} \, \rho^{\alpha} \geq \frac{1}{1-\alpha} \log \, N_{\lambda_{min}} (\lambda_{min})^{\alpha},
\end{equation}
for $0<\alpha <1$ where $\lambda_{min}$ is the minimum eigenvalue of the reduced density
matrix and $N_{\lambda_{min}}$ is the degeneracy of this eigenvalue.
Let us consider a black hole state with $L=2\ell$ sites.
To determine $\lambda_{min}$, we first notice that we can write the
reduced density matrix as
\begin{equation}\label{rhoell}
 \rho_\ell=\frac{M_\ell M_\ell^\dagger}{\mbox{Tr}(M_\ell M_\ell^\dagger)},   
\end{equation}
where
\begin{equation}\label{Mell}
\mbox{Tr}(M_\ell M_\ell^\dagger)=\langle BH_{2\ell}|BH_{2\ell} \rangle\equiv Z_{\ell},   
\end{equation}
and where the  $6^\ell\times 6^\ell$ matrix $M_\ell$ can be
represented as the sum over diagrams which appear as the
result of folding, cf.\ figure~\ref{fig:folded-pairing}. 
Moreover, we can write $M_\ell$ in a factorized form by splitting each folded configuration into an upper half diagram and a 
lower half diagram (a so-called link state, cf.\ Appendix~\ref{sec:implementation}).
An admissible half diagram consists of sequences of non-intersecting arches separated by
open strands that are not enclosed by arches. Given 
an upper and a lower half diagram with $k$ open strands there is
a unique way of gluing the two diagrams together to obtain a folded diagram
like the one appearing e.g.\ on the right hand side of figure~\ref{fig:composing}. Conversely, each folded diagram has
a unique decomposition into half diagrams.
Let us consider an admissible half diagram, $a$, with $\ell$ sites and $k$ open strands and let us denote the set of such diagrams as
${\cal A}_{\ell,k}$.
(The diagram in figure~\ref{fig:folded-pairing} corresponds to $\ell=4,k=2$ and the one on the right hand side of figure~\ref{fig:composing} to $\ell=5, k=1$.) To such a diagram we
associate the 
matrix $({ A}_a)_{{\mathbf s},{\mathbf u}}$ of size $6^\ell \times 6^k$ given by
\begin{equation}
({ A}_a)_{{\mathbf s,\mathbf u}}
=\prod_{(i,j)\in\mathcal P_a}\delta_{s_i s_j}
\prod_{r=1}^{k}\delta_{s_{p_r}u_r},
\end{equation}
with ${\mathbf s}=(s_1,\ldots,s_\ell)$, 
${\mathbf u}=(u_1,\ldots u_k)$,
where $\mathcal P_a$ is the set of pairs of sites connected by arches and $p_1<\cdots<p_k$ are the positions of the open strands.
Considering two allowed half-diagrams, $a$ and $b$, each with
$\ell$ sites and $k$ open strands we get the corresponding 
folded diagram by forming the matrix product
\begin{equation}
(A_a A_b^\dagger)_{\mathbf{s},\mathbf{t}}
={}
\prod_{(i,j)\in\mathcal{P}_a}\delta_{s_i s_j}
\prod_{(i,j)\in\mathcal{P}_b}\delta_{t_i t_j}
\prod_{r=1}^{k}\delta_{s_{p_r}t_{q_r}}.
\end{equation}
where the $q_r$ are the positions of the open strands of the
diagram $b$. Let us define ${\cal M}_{\ell, k}$ by
\begin{equation}
{\cal M}_{\ell,k}=\sum_{a\in\mathcal A_{\ell,k}}A_a,  
\end{equation}
where we note that by construction, ${\cal M}_{\ell,k}$ has rank at most $6^k$.
Then, we can write the matrix $M_\ell$ in the following way
\begin{equation}\label{Mell2}
M_\ell= I+\sum_{k=\ell-2,\ell-4,\ldots} {\cal M}_{\ell,k} {\cal M}_{\ell,k}^\dagger \equiv I+{\cal M}_\ell {\cal M}_\ell^\dagger.
\end{equation}
Here $I$ is the identity matrix which originates from the folded diagram of the type appearing in figure~\ref{fig:folded-pairing} with only straight lines passing through. 
We can thus conclude that $M_\ell$
is Hermitian and that $M_\ell-I$ is positive semidefinite as $\langle \psi |M_\ell-I |\psi\rangle= |{\cal M}_\ell^\dagger |\psi\rangle|^2 \geq 0$ for any $|\psi\rangle$. The eigenvalues of $M_\ell$ are therefore larger than or equal to one. In particular, the minimum possible eigenvalue, $m_{min}=1, $ is hugely degenerate as we can determine the dimension of the kernel of ${\cal M}_\ell^\dagger$ to be
\begin{eqnarray}
\mbox{dim} \ker {\cal M}_\ell^\dagger &=&6^\ell-\mbox{rank}\, {\cal M_\ell^\dagger} \nonumber \\
&\geq&6^\ell-6^{\ell-2}-6^{\ell-4}-\ldots \nonumber \\
&\geq& 6^\ell-\frac{6^\ell}{35}= \frac{34}{35}\, 6^\ell.
\end{eqnarray} 
Next, we wish to exploit the lower bound on the eigenvalues of $M_\ell$ to find a lower bound on the smallest eigenvalues of the density matrix, $\lambda_{min}$ Using the relation~(\ref{rhoell}) we see that we can establish such a bound by deriving an upper bound on $\langle BH_{2\ell}| BH_{2\ell}\rangle$. Taking the inner product between two spin configurations each with $\ell$ non-crossing pairings can give at most a factor $6^\ell$ corresponding to the case where the two 
pairings are identical. As the number of non-crossing pairings
with $\ell$ pairs is given by the Catalan number, $C_\ell$, we have
the upper and lower bounds
\begin{equation}
C_\ell\, 6^\ell\leq \langle BH_{2\ell}| BH_{2\ell}\rangle \leq C_\ell^2 \, 6^\ell.
\end{equation}
This means that we have
\begin{equation}
N_{\lambda_{min}}\,(\lambda_{min})^{\alpha} \geq \frac{34}{35} 6^{(1-\alpha)\ell} C_\ell^{-2\alpha}.
\end{equation}
Exploiting that 
\begin{equation}
C_\ell=\frac{1}{\ell+1} \binom{2\ell}{\ell}\sim \frac{4^\ell}{\sqrt{\pi}\ell^{3/2}} \text{ as }\ell\to \infty,
\end{equation}
we finally find
\begin{equation}
S_{\alpha}\geq \frac{\log(6)-\alpha \log(96)}{1-\alpha} \, \ell
+\frac{3\alpha}{1-\alpha} \log \ell + const.
\end{equation}
As $S_\alpha(L/2) \leq \frac{L}{2}\log(6)$ we learn that the R\'{e}nyi
entropy obeys a volume law for
\begin{equation}
\alpha < \alpha^*= \frac{\log(6)}{\log(96)}\approx 0.39.
\end{equation}
\vspace*{0.2cm}
We note that the volume law is the consequence of an exponentially 
decreasing smallest eigenvalue with an exponentially increasing degeneracy.

\begin{figure}[t]
\centerline{\includegraphics[width=8cm]{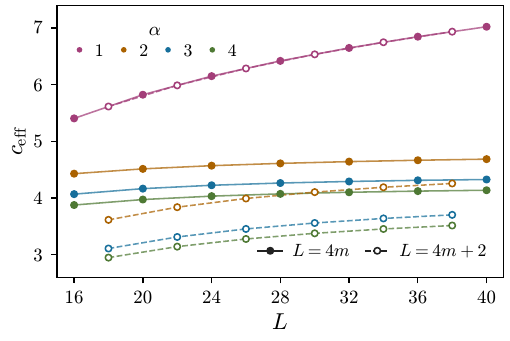}}
\caption{\label{fig:c_eff_SO6} \small The value of the effective central charge for the SO(6) BH states as extracted
from $S_\alpha(\frac{L}{2})$ for various values of $\alpha$. Here $c_{\text{eff}}$ is the same-
parity two-point logarithmic difference, cf.\ eqn.\ (\ref{ceff}).}
\end{figure}

For $\alpha>1$ one can prove that the entanglement entropy grows at most logarithmically with the volume and thus there must be a phase transition
somewhere between $\alpha=\alpha^*$ and $\alpha=1$. For the proof one starts
from the following relation, valid for $\alpha>1$
\begin{equation}
\lambda_{max}^\alpha\leq \sum_i\lambda_i^\alpha\leq \lambda_{max}^{\alpha-1}\sum_i\lambda_i =\lambda_{max}^{\alpha-1},
\end{equation}
with $\lambda_{max}$ the largest eigenvalue of the reduced density matrix. Taking the logarithm and dividing by $1-\alpha$ gives
\begin{equation}
-\log \lambda_{max} \leq S_\alpha \leq \frac{\alpha}{1-\alpha}\log \lambda_{max},
\end{equation}
where note that $S_{\infty}=-\log \lambda_{max}$.
The next step consists in bounding $\lambda_{max}$ using the relation~(\ref{maximizing}) with $|\Psi\rangle=|BH_{2\ell}\rangle$. This gives
\begin{eqnarray}\label{lammaxbound}
\lambda_{max}&\geq &\left|\frac{\langle BH_\ell \otimes BH_\ell|BH_{2\ell}\rangle}{Z_{\ell/2} \sqrt{Z_\ell}}\right|^2 \nonumber \\
&\geq&
\left|\frac{\langle BH_\ell \otimes BH_\ell|BH_{\ell}\otimes BH_{\ell}\rangle}{Z_{\ell/2} \sqrt{Z_\ell}}\right|^2 \nonumber\\
&=& \frac{Z_{\ell/2}^2}{Z_\ell}.
\end{eqnarray}
Finally, we need to find a lower bound for this quantity.
For simplicity, let us assume that $\ell/2$ is even, i.e.
\begin{equation}
\ell=4m.
\end{equation}
The uneven case gives a similar bound.
We can prove by combinatorial arguments that
\begin{equation}\label{lambdamaxbound}
Z_{2m}\leq  \binom{m+3}{3}^2\,Z_m^2.
\end{equation}
and we arrive at a lower bound for 
$\lambda_{max}$ as desired. Collecting everything, we find
\begin{equation}
S_\alpha  \leq \frac{6\alpha}{\alpha-1} \log \ell + const.
\end{equation}
In conclusion, the R\'{e}nyi entropies can grow at most logarithmically with $\ell$ for $\alpha>1$. We note that the numerics weakly support logarithmic growth over sublogarithmic growth.
Assuming logarithmic growth we could tentatively fit the R\'{e}nyi entropies for $\alpha>1$ to the expected Cardy-Calabrese expression~(\ref{eescaling}) and possibly extract an effective central charge. This is done in fig \ref{fig:c_eff_SO6}. Assuming the scaling for $\alpha>1$ to be logarithmic
we can extract an effective central charge for each value of $\alpha$ as follows
\begin{equation}\label{ceff}
c_{\text{eff}}(L)=\frac{6}{1+\frac{1}{\alpha}} \frac{S_\alpha(\frac{L}{2})-S_\alpha(\frac{L-4}{2})}{\log(\frac{L}{L-4})}.
\end{equation}
The entropies generically receive finite size corrections. As these corrections become insignificant in the $L\to \infty$ limit, this expression is agnostic to the form of the corrections and $c_{\text{eff}}$ should converge to a true value at large L. 
We note that the Cardy-Calabrese formula is derived for
integer values of $\alpha$ larger than one and analytically continued to other positive values 
of $\alpha$ including $\alpha=1$.
As seen in the figure the different R\'{e}nyi entropies do not
point towards the same value of the central charge. This fact speaks against a
2D CFT underlying our model. 
\label{wrongalphadep}
Another observation that speaks against a CFT interpretation
is the fact that the eigenvalue distribution of the reduced density matrix does not
behave as expected for an underlying CFT as we shall discuss later, cf.\ section~\ref{SU(2)Ent}.
 The situation
is different for the $SU(2)$ black hole, where we do not meet any of these two
obstructions to the CFT interpretation.

\begin{figure}[t]
\vspace*{0.8cm}
\centerline{\includegraphics[width=9cm]{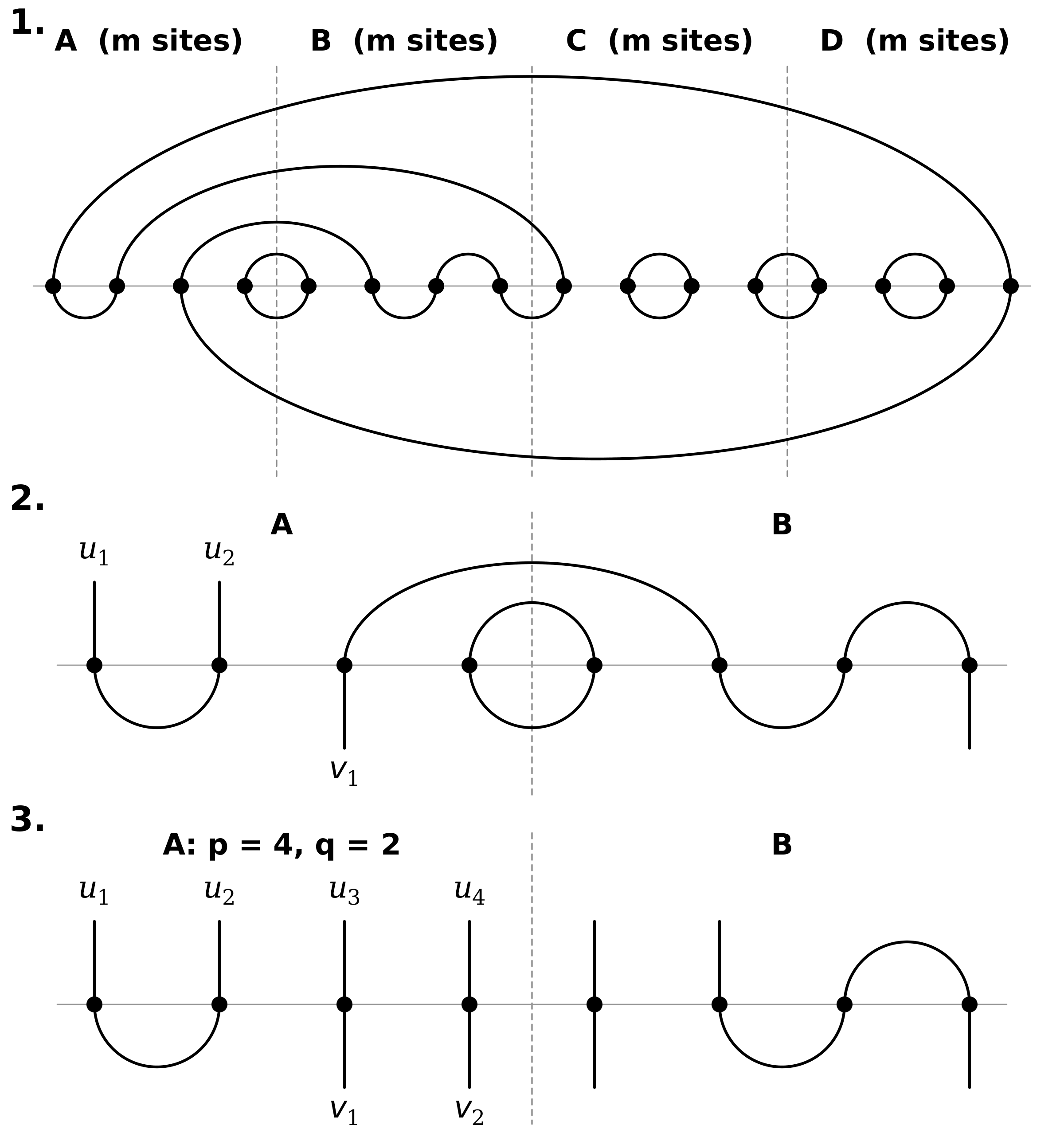}}
\caption{\label{fig:Fourpieces} \small Cutting a black
hole state of length $4m$ into four pieces.
}
\end{figure}

To prove the inequality~(\ref{lambdamaxbound})
let us start by considering the norm of the black hole
state $|BH_{4m}\rangle$. In figure~\ref{fig:Fourpieces} we show at the top
a diagram which contributes to the norm in the case 
$m=4$. 
\vspace*{0.2cm}
The diagram appears when one takes the
inner product of the black hole state (above the horizontal line) with its Hermitian conjugate (below the horizontal line) and each closed loop gives rise to a factor of 6.
In the middle part we show the result of cutting this diagram into two pieces each of length $2m$. This leaves a number of open strands on both sides of the cut and on 
both sides of the horizontal line. None of these open strands can be located beneath an arch.  Subsequently, we 
cut the resulting diagram into two diagrams each of length $m$ which produces further open strands (bottom picture). 
Let us now consider the left hand side of the lower figure and let us denote the number of open strands above and below its horizontal line as respectively $p$  and $q$. The numbers $p$ and $q$ are constrained by
\begin{equation}
p,q\in {\cal P}_m =
\{k\in\{0,\ldots,m\}\mid k\equiv m\pmod{2}\}.
\end{equation}
To each open strand we can associate
one out of 6 colours (corresponding to the six possible spin orientations of the underlying spin chain)  denoted as $u_1, u_2,\ldots, u_p$ above the horizontal line and as $v_1,v_2,\dots, v_q$ below the horizontal line. Furthermore, to
each black circle on the horizontal line we can associate a
delta-function equating the colours of the two strands
it connects (whether open or not). Internal colour indices are then understood to be summed over. In this way we associate a product of $\delta$-functions to each diagram of
type A in the lower plot, and for fixed $p$, $q$, 
${\bf u}\equiv (u_1,\ldots,u_p)$ and ${\bf v}\equiv (v_1,\ldots, v_q)$ we define the sum over all such diagrams
as $F_m^{(p,q)}({\bf u},{\bf v})$. Furthermore we introduce 
\begin{equation}\label{Fm}
||F_m^{(p,q)}||^2= \sum_{\substack{{\bf u}: \, l({\bf u})=p,  \\
{{\bf v}: \, l({\bf v})=q.}}} |F_m^{(p,q)}({\bf u}, {\bf v})|^2
\end{equation}
 where $l({\bf u})$ is the number of components of ${\bf u}$. This can be viewed as the square of the Hilbert-Schmidt norm of a matrix of size 
 $6^p\times 6^q$. In the following we will by $||\cdot||$ always mean the Hilbert Schmidt norm.
 Now, a diagram  with 
 open strands carrying indices $u_1, u_2,\ldots, u_p$ and $v_1,v_2,\dots, v_q$
 can be glued together with a reflected diagram of the same type, i.e.\
 a diagram characterized by vectors $\overline{\bf u}=(u_p, u_{p-1},\ldots, u_1)$ and $\overline{{\bf v}}=(v_q,v_{q-1},\dots, v_1)$ to produce a contribution to the norm of a black hole state of length
 $2m$ and conversely all non-vanishing contributions to the norm of the black hole 
 state have to be constructed in this way as we are only allowed to generate non-crossing arches. Thus we conclude
 \begin{equation}
 Z_m=\langle BH_{2m}|BH_{2m}\rangle  = \sum_{p,q}||F_m^{(p,q)}||^2.
 \end{equation}
 In the next step we wish to compute the norm of the black hole state
 of length $4m$ using as the starting point the leftmost diagram $A$
of length $m$. To construct a contribution to  
$\langle BH_{4m}|BH_{4m}\rangle$ we must choose how many of the open strands of diagram
A we connect to diagram B. The remaining open strands then have to be connected to diagram C or D. As above there is only one way of making the
connections when arches cannot cross.
 Let us denote the number of  upper and lower open strands of diagram A which gets connected to B as respectively $r$ and $s$, and
let us in analogy with relation~(\ref{Fm}) introduce the quantity
\begin{equation}
G_m^{(p,q,r,s)}({\bf x},{\bf y},{\bf z},{\bf w})=
\sum_{\substack{{\bf i}: \, l({\bf i})=r \\
{\bf j}: \, l({\bf j})=s}} F_m^{(p,q)} ({\bf x}\,{\bf i}, {\bf z}
\,{\bf j})
F_m( \overline{{\bf i}} \,{\bf y}, \overline{{\bf j}}\, {\bf w}),
\end{equation}
where the boldface objects are multi-indices and e.g.\ ${\bf x}\, {\bf i}$ denotes the concatenation of the two multi-indices ${\bf x}$ and ${\bf i}$. 
For simplicity we have left out the upper indices on the second $F_m$, these are understood to be $(r+ l({\bf y}), s+l({\bf w}))$.
This object can be viewed  as (or rather embedded in when supplemented with the appropriate amount of zeros) a matrix of dimension 
$D_{2m} \times D_{2m}$ with 
\begin{equation}
D_{2m}=\sum_{k=0}^{m} 6^{2k}.
\end{equation}
We can bound the Hilbert Schmidt norm of this matrix in the following way 
\begin{eqnarray}
||G_m^{(p,q,r,s)}||^2   &\leq& ||F_m^{(p,q)} ||^2 \sum_{p_B,q_B} ||F_m^{(p_B,q_B)}||^2 \nonumber
\\
&\leq &
||F_m^{(p,q)} ||^2 Z_m \label{HSbound}
\end{eqnarray}
where in the first step we made use of
Cauchy-Schwarz's inequality.
Next, we can write 
\begin{eqnarray}
    Z_{2m}&=&\langle BH_{4m}|BH_{4m}\rangle  \nonumber\\
    &=& \left| \left|\sum_{p,q} \sum_{r=0}^p\sum_{s=0}^q
    G_m^{(p,q,r,s)}\right|\right|^2 
    ,\nonumber \\
    &\leq& \left[\sum_{p,q} \sum_{r=0}^p\sum_{s=0}^q
   \left| \left| G_m^{(p,q,r,s)}\right|\right|\right]^2 \nonumber  \\
    & \leq & \left[\sum_{p,q} (p+1)(q+1) ||F_m^{(p,q)}||\right]^2 \, Z_m \nonumber \\  
    &\leq &  \binom{m+3}{3}^2\,Z_m^2
\end{eqnarray}
Here the first square appears because we glue the block AB to the block CD. 
Furthermore, we make use of the triangle inequality to go from line two to line three and the Cauchy Schwarz inequality to go from line four to
line five. 
Finally, we evoke the relation~(\ref{HSbound}) to go from line three to line four. We note that the arguments above are easily extended to the
case where the segments $A$ and $B$  are not of the same length (but $|A|=|D|$ and $|B|=|C|$) and give rise to the more general bound
\begin{equation}\label{generalbound}
Z_m\leq  \binom{k+3}{3}^2\,Z_k Z_{m-k},
\end{equation}
which we shall make use of later.

\subsection{Krylov complexity} 

\begin{figure}[t]
\vspace*{0.8cm}
\centerline{\includegraphics[width=9cm]{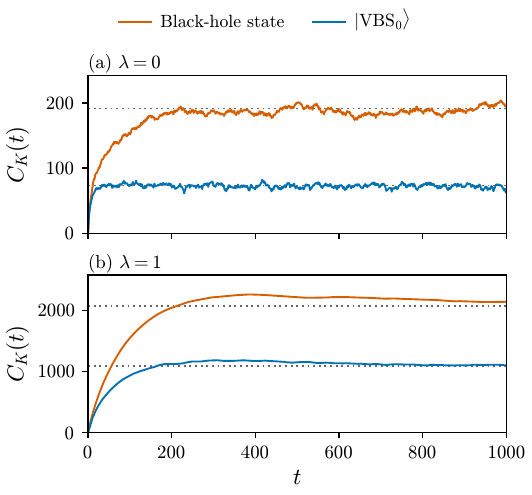}}
\caption{\label{fig:KrylovSO6} \small Krylov complexity for the $SO(6)$ black hole state and $\ket{\text{VBS}_0}$ with $L=14$ for
 the integrable $SO(6)$ spin chain $(\lambda=0)$
and for a chaotic version $(\lambda=1)$, cf.~eqn.(\ref{SO6lambda}).}

\end{figure}

In figure~\ref{fig:KrylovSO6} we show for $L=14$ the Krylov complexity $C_K(t)$ for the black hole state and the 
valence bond state $|\mbox{VBS}_0\rangle$ in respectively
the integrable $SO(6)$ spin chain and in a non-integrable version
with Hamiltonian, $H_{\lambda}$ defined by
\begin{equation}\label{SO6lambda}
H_{\lambda}=\sum_{i=1}^L h_{i,i+1}+\lambda h_{i,i+2},   
\end{equation}
where $h$ was given in equation~(\ref{HamSO6}).
By the mean adjacent-gap ratio test \cite{OganesyanHuse2007,AtasEtAl2013} this system is well within its chaotic regime when $L=14$ and $\lambda=1$ which is the case considered in figure~\ref{fig:KrylovSO6}, cf.\ Appendix~\ref{inttest}.

\vspace*{0.2cm}

The plots illustrate well that the Krylov spread complexity depends both on the state and on the Hamiltonian. The dimension of the Hilbert space available during time evolution from the BH state is 
the same for the chaotic Hamiltonian as the integrable one, as they both are equal to the dimension of the BH symmetry sector, in this case $5256$ for the BH states and the $ \lambda=1$ VBS state and $637$ for the $\lambda=0$ VBS state. The reason for the larger Krylov complexity at $\lambda=1$ is a more even spread over the eigenstates. Furthermore, the fact that the Krylov complexity exhibits a peak before saturation in the chaotic case but 
rather approaches its saturation value from below in the integrable case is in line with earlier observations and predictions~\cite{Balasubramanian:2022tpr,Erdmenger:2023wjg,Balasubramanian:2023kwd,Camargo:2024deu,Alishahiha:2024vbf,Baggioli:2024wbz,Caputa:2026hvh}.
Finally, the more pronounced temporal fluctuations of the Krylov complexity in the integrable case are likewise consistent with previous investigations of Krylov dynamics~\cite{Camargo:2024deu,Alishahiha:2024vbf} where it was argued that the enhanced occurrence of small energy differences in integrable spectra can give rise to slowly oscillating contributions to the complexity and consequently delay equilibration.
 The difference between
the black hole state and the valence bond state manifests itself in the
spread complexity for the former state 
saturating at a larger value.

\subsection{Thermal properties}
To exhibit the thermal properties of the $SO(6)$ black hole state encoding the thermal one-point functions of
${\cal N}=4$ SYM we will first compare the time averaged
expectation value of the emptiness formation probability computed in respectively the diagonal ensemble and the infinite
temperature ensemble. Finding the expectation value in the infinite temperature ensemble requires us to evaluate the 
group integral~(\ref{groupInt-EFT}). This group integral can not be evaluated exactly but one can determine its thermodynamical limit~(\ref{thermolimit}) 
\begin{equation}\label{thermolimit}
 L,n\rightarrow \infty ,\qquad \frac{n}{L}-{\rm fixed},
\end{equation}
by a saddle point approximation.  In this limit one expects the following behaviour 
\begin{equation}\label{expEFT}
 \left\langle P(n)\right\rangle\stackrel{n,L\rightarrow \infty }{\simeq } \,{\rm e}\,^{-Lf(n/L)}.
\end{equation}
The computation readily generalizes to $SO(2a+2)$, which we shall consider in the following. It also includes the
$SU(2)$ case as we can exploit the isomorphism $SO(4) \sim SU(2) \times SU(2)$.

We assume that the saddle-point of the integral (\ref{groupInt-EFT}) lies in the invariant torus. The invariant torus of an $SO$ group is parameterized by independent rotations in the $a+1$ orthogonal planes, through angles $\theta _1,\ldots ,\theta _{a+1}$. The element of the invariant torus rotates the highest weight by a  phase  $\theta _1$. The group integral is then estimated as
\begin{eqnarray}
 \left\langle P(n)\right\rangle&\sim& \frac{1}{Z}\int_{}^{}
 d\theta _1\ldots d\theta _{a+1}\,
 \,{\rm e}\,^{in\theta _1}  \times  \nonumber \\
 &&\left(2\cos\theta _1+\ldots +2\cos\theta _{a+1}\right)^{L-n}.
\end{eqnarray}
The integrand is obviously maximized by $\theta _2=\ldots =\theta _{a+1}=0$, and if $n=0$ also by $\theta _1=0$, so $Z$ can be replaced by $(2a+2)^L$. The number of singlets is of the same order as the total number of states.

All in all,
\begin{equation}
  \left\langle P(n)\right\rangle\sim \frac{2^{-n}}{(a+1)^L}
  \int_{}^{}d\theta \,
  \,{\rm e}\,^{in\theta }\left(a+\cos\theta \right)^{L-n}.
\end{equation}
The complex saddle point of this integral is given by
\begin{equation}
 \,{\rm e}\,^{i\theta }=\frac{1-2x}{\sqrt{1-2x+a^2x^2}+ax}\,,
\end{equation}
where again $x=n/L$. Substituting this back into the integrand we get an expression of the type~(\ref{expEFT})
with
\begin{align}
 f(x)&=\ln(1+a)+x\ln 2+(1-2x)\ln(1-2x) \nonumber \\
 &-(1-x)\ln(1-x)
 +x\ln\left(\sqrt{1-2x+a^2x^2}+ax\right) \nonumber \\
 &-(1-x)\ln\left[\sqrt{1-2x+a^2x^2}+a(1-x)\right]. \label{fSO6}
\end{align}
The $SO(6)$ result is obtained by setting $a=2$. We also notice that by setting $a=1$ we should get twice the result for
the $SU(2)$ case which we will compute later by a different method. 

We can calculate the energy per site of the $SO(6)$ spin chain, $e$,  as  
\begin{equation}
e=\frac{\langle H\rangle}{L}=\langle h_{i,i+1}\rangle,    
\end{equation}
with $h_{i,i+1}$ given in~eqn.~(\ref{HamSO6}). 
With the infinite temperature density matrix given by 
$\rho_{\infty}=I/6^l$, we find 
\begin{equation}\label{EinfT}
e_{ T=\infty} = \mbox{Tr} (\rho_{i,i+1} h_{i,i+1})=\frac{\mbox{Tr}\,  h_{i,i+1} }{36}= \frac{11}{6}\approx 1.833.
\end{equation}
Numerically, we find the following value for the average energy density
\begin{equation}
  e_{BH} \approx 3.62, 
\end{equation}
which exceeds the one of the infinite temperature ensemble. For comparison, we give below the minimum energy density of the chain, $e_{min}$,
obtained for its vacuum state, as well as the maximum energy density, $e_{max}$~\cite{Minahan:2002ve}
\begin{equation}
e_{min}=0,\hspace{0.5cm} e_{max}= \pi+2\log 2\approx 4.52.
\end{equation}
We
can demonstrate analytically that the black hole energy density is larger than the energy density given in eqn.~(\ref{EinfT}). For that purpose, let us consider the density matrix corresponding to the first two elements of the spin chain, $\rho_{1,2}$. This matrix is bound to be of the form $\rho_{1,2}= a I+ b K$, as the occurrence of the permutation operator is forbidden by the non-crossing constraint on the arches. From this observation we immediately get the relations
\begin{eqnarray}
1&=&\mbox{Tr} \rho_{1,2}= 36 a+ 6b, \\
\langle K\rangle &=& \mbox{Tr}(\rho_{1,2} K)=6a + 36 b,
\end{eqnarray}
which allows us to express the energy density of the black hole state as
\begin{equation}
e_{BH}=\frac{12+ 5\langle K\rangle}{7}.    
\end{equation}
To get a lower bound on $\langle K \rangle$, let us write $K$ as
\begin{equation}
    K=|\Omega\rangle \langle \Omega|, \hspace{0.5cm}
    |\Omega\rangle =\sum_{a=1}^6 |a,a\rangle,
\end{equation}
and let us define the operator 
\begin{equation}
 C= \langle \Omega_{12}|\,\otimes \ I_{2m-2}.   
\end{equation}
Then we can write 
\begin{equation}
\langle K\rangle =\frac{\langle BH_{2m}| C^\dagger C|BH_{2m}\rangle}{Z_m}
\geq 36 \, \frac{Z_{m-1}}{Z_m},
\end{equation}
where the inequality sign follows from the fact that all contributions to the inner product are positive which means that we can bound the product from  below by including only the contributions  obtained from terms where
the two first sites in the black hole state are connected by an arch.
Now, making use of the general bound~(\ref{generalbound}) and noticing that
$Z_1=6$ we get
\begin{equation}
 \frac{Z_{m-1}}{Z_m} \geq \frac{1}{96},   \label{Zbound2}
\end{equation}
which finally implies
\begin{equation}
e_{BH}\geq \frac{12+5\cdot \frac{3}{8}}{7}=\frac{111}{56} > e_{T=\infty}.    \end{equation}

\begin{figure}[h]
\vspace*{0.6cm}
 \centerline{\includegraphics[width=9.0cm]{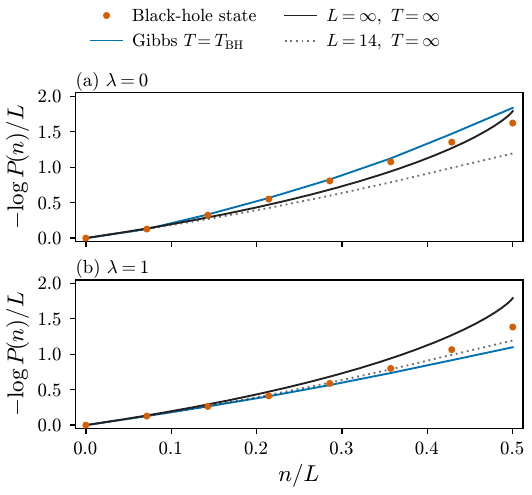}}
\caption{\label{fig:thermalfitSO(6)} \small Upper panel: 
The emptiness formation probability (EFP)
computed in the diagonal ensemble for $L=14$ (orange circles) and in the infinite temperature ensemble for respectively $L=14$
(dashed curve) and  $L\rightarrow \infty$ (solid black curve). The solid blue curve shows the EFP
 computed in the
thermal ensemble given by the temperature extracted from 
the numerically determined  energy density $T_{\rm BH}=-3.693$. The finite $L$ and Gibbs curves were computed in the black hole symmetry sector.
 Lower panel: The same quantities for a chaotic version of the $SO(6)$ spin chain defined in eqn.~(\ref{SO6lambda}) and $T_{\rm BH}=32.146$.}
 \end{figure}

In figure~\ref{fig:thermalfitSO(6)} we show the expectation value of the emptiness formation probability 
computed in the diagonal ensemble for $L=14$ (orange circles) and in the infinite temperature ensemble for respectively $L=14$
(dashed curve) and 
$L\rightarrow \infty$ (solid black curve) as given by 
eqns.~(\ref{expEFT}) and~(\ref{fSO6}).
Furthermore, we show the same quantity computed in the
thermal ensemble given by the temperature extracted from 
the average energy density (solid blue curve). The extracted temperature is negative when $e_{BH}>e_{T=\infty}$.

For comparison we show the same plot for a chaotic version of 
the $SO(6)$ spin chain the Hamiltonian given in eqn.~(\ref{SO6lambda}). According to the mean 
adjacent-gap ratio test \cite{OganesyanHuse2007,AtasEtAl2013} this Hamiltonian is chaotic for $L=14$ and $\lambda=1$ which
is the case considered in the figure.

We observe that in both figures all curves nearly coincide for small values of $n/L$, where the emptiness formation probability can be regarded as a local observable and the eigenstate thermalization hypothesis is expected to be applicable. 
Interestingly, the EFP computed in the diagonal ensemble appears to be equally well approximated by its Gibbs ensemble counterpart, irrespective of whether the Hamiltonian is integrable or chaotic. This suggests that the additional conserved charges in the integrable case play only a minor role for this particular observable.

\begin{figure}[h]
\vspace*{0.6cm}
 \centerline{\includegraphics[width=9.0cm]{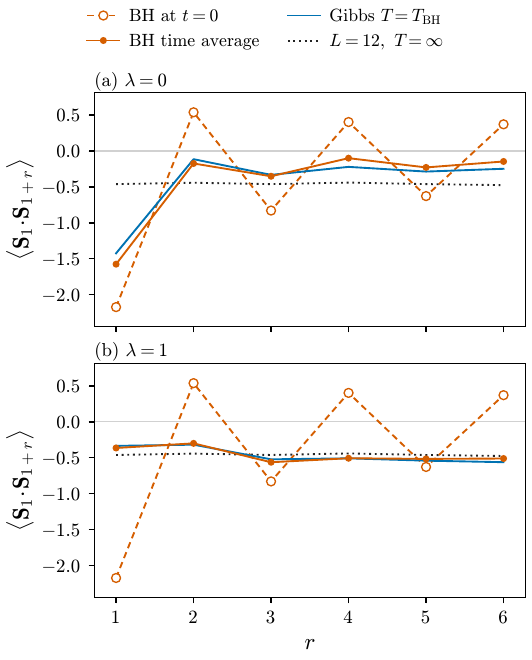}}
\caption{\label{ThermalizationSO6} \small The spin-spin correlation function at time zero and when time averaged for the $SO(6)$ black hole state with $L=12$ and the same quantity computed in the infinite temperature and the Gibbs ensemble. Upper panel: integrable case.
Lower panel: chaotic case.}
 \end{figure}

As a further window into the thermalization properties of the black hole state we have computed its spin-spin correlation function at 
time zero as well as its time averaged version
and compared them to the same quantity evaluated in the
thermal ensemble corresponding to respectively infinite temperature and
the temperature obtained from the energy density. Again, we have investigated the question both in the case of an integrable and a chaotic Hamiltonian, and the results of our analysis are given in figure~\ref{ThermalizationSO6}.

We observe that the spin-spin correlation functions at $t=0$ deviate considerably from the thermal expectation values, whether computed in the Gibbs ensemble at the temperature fixed by the energy density of the initial state or in the infinite-temperature ensemble. The infinite-time averages are much closer to the corresponding Gibbs ensemble values, thus providing evidence for thermalization. The deviations from the Gibbs ensemble values are slightly more pronounced in the integrable case, suggesting that the additional conserved charges may play a role for this observable. Finally, we note that in the chaotic case the Gibbs ensemble values are almost identical to those of the infinite-temperature ensemble.

\section{The $SU(2)$ black hole \label{SU(2)BH}} 
\subsection{Entanglement entropy \label{SU(2)Ent}}
\begin{figure}[t]
\centerline{\includegraphics[width=8cm]{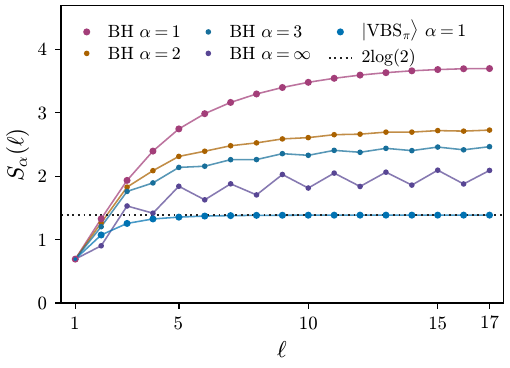}}
\caption{\label{fig:EEfit1} \small The R\'{e}nyi entropies as a function of $\ell$ for the 
black hole state as well as the von Neumann entropy for the integrable  state $|\text{VBS}_\pi\rangle$ at $L=34$. For  the latter 
we show the large-$L$ limiting value of
$2\log2$.}
\end{figure}

We have computed
the R\'{e}nyi entropies for the black
hole state and the von Neumann entropy of its integrable cousin defined in eqns.~(\ref{VBSSU2})
and (\ref{VBSSU2II}) for $L = 34$ and present the results in figure~\ref{fig:EEfit1}.
We remark that the entanglement entropy of the integrable state $|\mbox{VBS}_\pi \rangle$
in eqn. (\ref{VBSSU2}) saturates at the value $2\log 2$.
The explanation is analogous to the $SO(6)$ case, the
only difference being that a single cut singlet bond
results in an entanglement entropy of $\log 2$ instead of $\log 6$. Again an additional $\log 2$ arises
when one constructs the density matrix of the linear combination from the density matrices of the two states which
become orthogonal in the large-$L$ limit.
 The convergence to the asymptotic value is slower
in the $SU(2)$ case as the overlap between the valence
bond state $|\mbox{VBS}_\epsilon\rangle$ and its one-site translated   version behaves 
as $2^{1-L/2}$ relative to the norm of each, as opposed to $6^{1-L/2}$ in the $SO(6)$ case.

\begin{figure}[t]
 \centerline{\includegraphics[width=8cm]{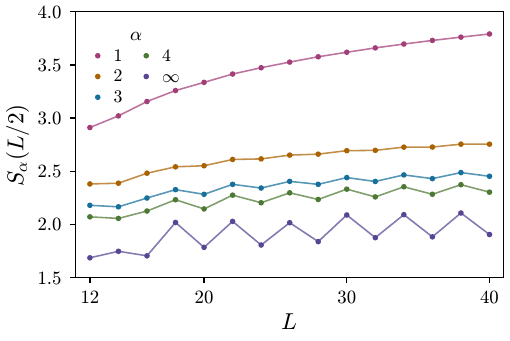}} 
\caption{\label{fig:Renyis} \small The  half-chain R\'{e}nyi entropies $S_\alpha(L/2)$ for $\alpha=1,2, 3, 4, \infty$ for the $SU(2)$ black hole state as a function of $L$.}
\end{figure}

Again the black hole state has a very different scaling behavior
which requires a more detailed investigation. In this spirit we
have investigated the half-chain R\'{e}nyi entropies for various values of $\alpha$ as a function of $L$. Again the results point towards a linear scaling
(volume law) for small values of $\alpha$ and a different, slower
scaling for larger values of $\alpha$. 
Accordingly, by adjusting the argument given for the $SO(6)$ case we can prove that the R\'{e}nyi entropies do indeed obey a volume law for $\alpha$
less than a certain value, $\alpha^*$. The strategy of the proof is the same as for the $SO(6)$ case, e.g.\ the folding idea depicted in figure~\ref{fig:folded-pairing} works the same way except that when constructing $M_\ell$ there will be certain
signs appearing due to the different nature of the two-site singlet of $SU(2)$ compared to the $SO(6)$-singlet with the former being constructed using an $\epsilon$-symbol and the latter using a 
$\delta$-symbol. More precisely, the relation~(\ref{Mell2}) gets modified to
\begin{equation}
M_\ell= I+\sum_{k=\ell-2,\ell-4,\ldots} (-1)^r{\cal M}_{\ell,k} {\cal M}_{\ell,k}^\dagger,
\end{equation}
where $r$ is the number of singlets on one side of the
folded diagram. The sign occurs because the folding changes the order of the spins appearing in a lower singlet. We can no longer
conclude that $m_i=1$ is the lowest eigenvalue of $\cal M_\ell$, but
this eigenvalue is still hugely degenerate since it holds that
$\mbox{rank}\, {\cal M}_{\ell,k}\leq 2^k$ and therefore
\begin{eqnarray}
\mbox{dim} \ker {(M_\ell-I)} &=&2^\ell-\mbox{rank}\, {(M_\ell-I)} \nonumber \\
&\geq&2^\ell-2^{\ell-2}-2^{\ell-4}-\ldots \nonumber \\
&\geq& 2^\ell-\frac{2^\ell}{3}= \frac{2}{3}\,2^\ell.
\end{eqnarray} 
For $SU(2)$ the bound on the norm of the black hole state takes the form
\begin{equation}
\langle BH_{2\ell}| BH_{2\ell}\rangle \leq C_\ell^2 \, 2^\ell.
\end{equation}
Therefore we have the following bound on the R\'{e}nyi entropy
\begin{equation}
S_{\alpha}=\frac{1}{1-\alpha} \log\, \mbox{Tr} \, \rho^{\alpha} \geq \frac{1}{1-\alpha} \log \, N_{\lambda}\, \lambda^{\alpha},
\end{equation}
with $\lambda=1/\langle BH_{2\ell}| BH_{2\ell}\rangle $ and
$N_{\lambda}\geq 2^{\ell+1}/3$. Collecting everything we find
\begin{equation}
S_\alpha \geq\frac{(1-5\alpha)\log(2)}{1-\alpha} \ell
+\frac{3\alpha}{1-\alpha} \log \ell + const.,
\end{equation} 
which tells us that the R\'{e}nyi entropy obeys a volume law for
\begin{equation}
\alpha<\alpha^*= \frac{1}{5}.
\end{equation}
Unlike for $SO(6)$ we are unable to prove that the entropy scales at most logarithmically with $\ell$ for
$\alpha>1$. The proof for the $SO(6)$ case does not
carry over as the second inequality sign in 
relation~(\ref{lammaxbound}) does not hold for $SU(2)$.
This is due to the fact that individual terms contributing to overlaps are no
longer strictly positive. Numerical investigations, however, point towards logarithmic behaviour for
$\alpha>1$.
 In figure~\ref{fig:Renyis} we
show the behaviour of the half-chain R\'{e}nyi entropies for selected values of $\alpha$ larger than or equal to one.

\begin{figure}[t]
\vspace*{0.6cm}
 \centerline{\includegraphics[width=8cm]{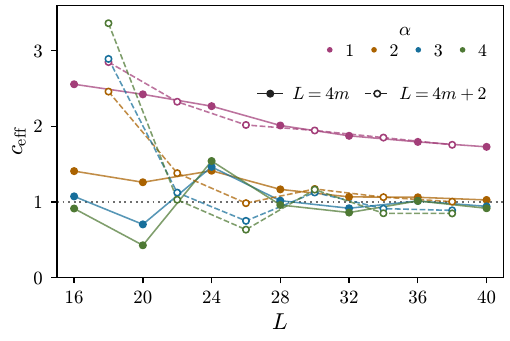}}
\caption{\label{fig:Renyifit} \small The value of the effective
central charge as extracted from $S_\alpha(\frac{L}{2})$ for various 
values of $\alpha$. Here $c_{\text{eff}}$ is the same-parity two-point logarithmic difference, cf.\ eqn.~(\ref{ceff}).}
\end{figure}

 If the BH state
were described by a 2D CFT the effective central charge
$c_{\text{eff}}$ should
be independent of $\alpha$. In figure~\ref{fig:Renyifit} we plot the effective
central charge as a function of the size of the black hole for various values of
$\alpha$ larger than or equal to one. 

We observe that the effective central charges
for $\alpha =2,3,4$ all seem to converge to the value $c_{\text{eff}}=1$, whereas
the effective central charge for $\alpha=1$ behaves differently. This could be taken
as a signal that the transition from linear to logarithmic growth takes place around $\alpha=1$. We thus have the situation that at least  part of the spectrum of the reduced density matrix for the $SU(2)$ black hole state (more precisely the part with the larger eigenvalues) shows the features of the spectrum characterizing a 2D CFT. We note that the absence of higher harmonics visible in fig \ref{fig:EEfit1} is consistent with the features of a spectrum characterizing a 2D CFT.

We can quantify this further by comparing the actual eigenvalue distribution with 
 the distribution characteristic of a CFT which is universal and was determined in~\cite{Calabrese:2008iby} to be 
\begin{equation}\label{CL-distr}
\begin{aligned}
P(\lambda)
  &= \delta(\lambda_{\max}-\lambda) \\
  &\quad + \frac{b\,\theta(\lambda_{\max}-\lambda)}
                 {\lambda\sqrt{b\ln(\lambda_{\max}/\lambda)}}\,
    I_1\!\left(2\sqrt{b\ln(\lambda_{\max}/\lambda)}\right),
\end{aligned}
\end{equation}
where $I_1$ is the modified Bessel function of the first kind and where
$b=-\log \lambda_{\max}$. If one looks carefully at the derivation in~\cite{Calabrese:2008iby}, 
the salient feature ensuring the agreement with CFT is  exponential dependence on the scaling variable $\sqrt{b\ln(\lambda_{\max}/\lambda)}$:
\begin{equation}
 P(\lambda)\sim \frac{1}{\lambda} \,{\rm e}\,^{2\sqrt{b\ln(\lambda_{\max}/\lambda)}}.
\end{equation}
The exponential behavior should persist over a sufficiently wide range of
eigenvalues, extending down to $\lambda_i\sim\lambda_{\max}^{\nu}$
for any fixed $\nu>1$.
While this exponential scaling follows from the large-argument
asymptotics of the Bessel function, the precise form of the
prefactor and deviations from the asymptotic behavior near the
upper edge of the spectrum are immaterial for reproducing the
CFT predictions. A detailed derivation can be found in the original work~\cite{Calabrese:2008iby}, but we feel it is important to demonstrate how the CFT predictions
emerge directly from the simplified exponential distribution,
without invoking its full Bessel-function form.  

In a CFT, the moments of the reduced density matrix are expressed through a two-point function of the twist operator whose scaling dimension is universal and depends only on the central charge, thus \cite{Calabrese:2004eu}:
\begin{equation}
 R_\alpha \equiv \int_{}^{}d\lambda \,P(\lambda )\lambda ^\alpha 
 =c_\alpha \left(\frac{L}{\pi }\sin\frac{\pi \ell}{L}\right)^{-\frac{c}{6}\left(\alpha -\frac{1}{\alpha }\right)}.
\end{equation}
The argument originates from the replica trick and holds, strictly speaking, for integer $\alpha >1$. The overall constant $c_\alpha $ is a non-universal remnant of lattice artifacts.
The largest eigenvalue of the density matrix is known to scale as a power of the arc length~\cite{Calabrese:2008iby}: 
\begin{equation}
 b=\frac{c}{6}\,\ln\left(\frac{L}{\pi }\sin\frac{\pi \ell}{L}\right)+\,{\rm const}\,,
\end{equation}
again up to a non-universal constant. So CFT predicts that
\begin{equation}\label{CFT-for-R}
 R_\alpha =c'_\alpha \,{\rm e}\,^{-b\left(\alpha -\frac{1}{\alpha }\right)}
 =c'_\alpha \,\lambda _{\rm max}^{\alpha -\frac{1}{\alpha }}.
\end{equation}
The R\'enyi entropy $S_\alpha$ is related to $R_\alpha $ by $S_\alpha =\ln R_\alpha /(1-\alpha )$.

The moments of the exponential distribution,
\begin{equation}
 R_\alpha \sim \int d\lambda \,\lambda ^{\alpha-1} 
 \,{\rm e}\,^{2\sqrt{b\ln(\lambda_{\max}/\lambda)}},
\end{equation}
can be calculated in the saddle-point approximation, which is justified 
in the thermodynamic limit when $b$ is large. The saddle point lies at 
\begin{equation}
 \lambda _*=\lambda _{\rm max}\,{\rm e}\,^{-\frac{b}{\alpha ^2}}
 =\lambda _{\rm max}^{1+\frac{1}{\alpha ^2}},
\end{equation}
and the integral boils down to 
\begin{equation}
 R_\alpha \sim \lambda _{\rm max}^\alpha \,{\rm e}\,^{\frac{b}{\alpha }}.
\end{equation}
The result agrees with the CFT prediction (\ref{CFT-for-R}) up to a constant that is anyway expected on account of non-universal UV effects. Requiring that  the moments match (\ref{CFT-for-R}) exactly, and not only in the saddle-point approximation,  imposing the normalization condition $R_1=1$ and, importantly, assuming that the non-universal constant $c'_\alpha $ does not depend on $\alpha $ uniquely fixes the distribution. We refer to the original work  \cite{Calabrese:2008iby} for the derivation which results in the Bessel formula (\ref{CL-distr}). 

\begin{figure}[t]
\vspace*{0.6cm}
 \centerline{\includegraphics[width=8cm]{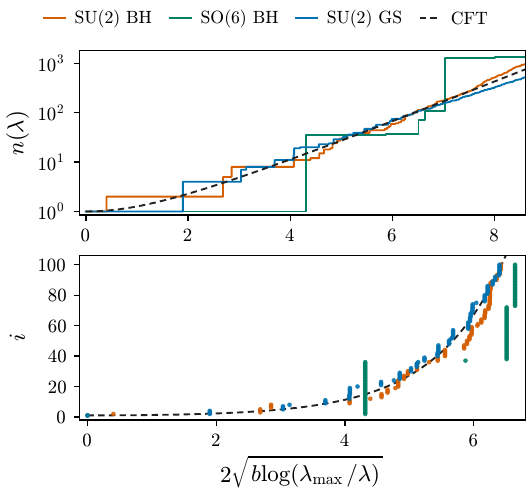}}
\caption{\label{spectrumfit} \small Upper panel: The mean number of
eigenvalues of the reduced density matrix larger than a given value, $n(\lambda)$, for a CFT, for the $SU(2)$ black hole state, for the
$SO(6)$ black hole state and for the ground state of the anti-ferromagnetic Heisenberg spin chain (GS). The ground state spectrum was obtained by DMRG with $\chi=2048$.
Lower panel: the 100 largest eigenvalues of the reduced density
matrix versus the expected CFT eigenvalue distribution for the same systems.}
\end{figure}

In the upper panel of figure~\ref{spectrumfit} we display the 
mean number of eigenvalues $n(\lambda)$ larger than a given value $\lambda$ for the $SU(2)$ black hole state and the $SO(6)$ black hole state
as a function of $2\sqrt{b\ln(\lambda_{\max}/\lambda)}$ together with the CFT prediction 
\begin{equation}
 n(\lambda)= \int_{\lambda}^{\lambda_{max}} d\lambda' P(\lambda')
 =I_0\!\left(2\sqrt{b\ln(\lambda_{\max}/\lambda)}\right). 
\end{equation}
In the spectrum the large eigenvalues are responsible for logarithmic scaling while the more numerous small eigenvalues are responsible for the linear phase. Therefore the small eigenvalues corresponding to larger values of $2\sqrt{b\ln(\lambda_{\max}/\lambda)}$ do not match the CFT distribution.
For comparison we show the same quantity for 
the ground state of the anti-ferromagnetic Heisenberg model for which a
CFT description corresponding to $c=1$ is known to emerge in the continuum limit~\cite{Latorre:2003kg,Korepin:2004zz,Affleck:1986bv}. More precisely, the underlying CFT
is the $SU(2)_1$ WZW model. 
In the lower panel we show the distribution of the largest 100 eigenvalues compared to the CFT expectation. Indeed, for the $SU(2)$ black hole the distribution of the larger eigenvalues of the reduced density matrix shares the qualitative features of the eigenvalue distribution for a CFT. 

The possibility of a CFT description is noteworthy given that it would pertain to a special excited-state wavefunction rather than to the low-energy sector of the spin-chain Hamiltonian. Nonetheless the entanglement entropy of the black hole state is apparently 
consistent with 
an underlying CFTs of central charge one (fig.~\ref{fig:Renyifit}). All $c=1$ CFTs are described by a compact boson $\phi\sim\phi+2\pi R$ with the logarithmic propagator (a formal proof of this statement is surprisingly complicated \cite{Eberhardt:2026qqm}). At the self-dual radius $R=1/\sqrt{2\pi}$ the CFT has an emergent $SU(2)$ symmetry and is equivalent to the $SU(2)_1$ WZW model. The finite-size corrections to the entanglement entropy are sensitive to the lowest operator of the CFT and in principle determine the radius, but our data is not accurate enough. Given the $SU(2)$ symmetry of the spin chain the $SU(2)_1$ WZW CFT is again the most likely suspect.
One could try to get further insight into the prospective CFT by studying the behaviour of correlation functions. In section~\ref{SU2thermal} we
will study the spin-spin correlation function from a thermalization perspective. 

The eigenvalue distribution for the $SO(6)$ black hole  
shows considerable deviations from the CFT expectation
which  together with the absence of the expected $\alpha$-dependence of its R\'{e}nyi entropies (cf.\ page~\pageref{wrongalphadep}) 
weighs against a CFT interpretation for that case.

\subsection{Krylov Complexity}

\begin{figure}[t]
\vspace*{0.8cm}
\centerline{\includegraphics[width=9cm]{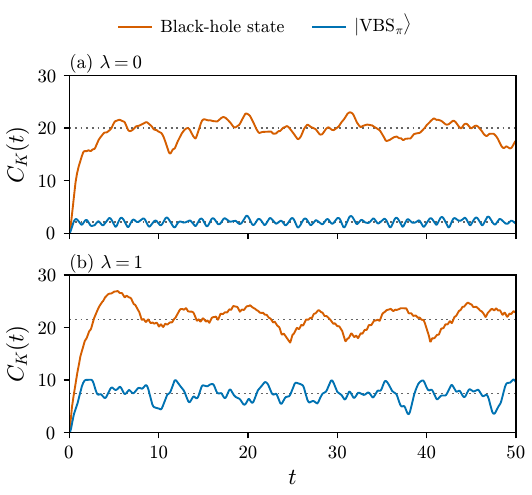}}
\caption{\label{fig:KrylovSU2} \small The Krylov complexity for the $SU(2)$ black hole state and $\ket{\text{VBS}_\pi}$ ($L=16$) for 
respectively the integrable $SU(2)$ spin chain and its non-integrable version given in~(\ref{SU2lambda}).}
\end{figure}

In figure~\ref{fig:KrylovSU2} we show for $L=16$ the Krylov complexity $C_K(t)$ for the black hole state and the 
valence bond state $|\mbox{VBS}_\pi\rangle$ in respectively
the integrable $SU(2)$ spin chain and in a non-integrable version
with Hamiltonian, $H_{\lambda}$, defined by
\begin{equation}\label{SU2lambda}
H_{\lambda}=\sum_i {\bm \sigma}_i\cdot {\bm \sigma}_{i+1}+
\lambda {\bm \sigma}_i\cdot {\bm \sigma}_{i+2}.
\end{equation}
 By the mean 
adjacent-gap ratio test \cite{OganesyanHuse2007,AtasEtAl2013} this system is well within its chaotic regime when the parameters
are chosen as on the plot, cf.\ Appendix~\ref{inttest}.

\vspace*{0.2cm}

The oscillations in the Krylov complexity are considerably more pronounced for the $SU(2)$ spin chain than for its $SO(6)$ counterpart at the same chain length. This may be attributed to the larger effective Hilbert space dimension in the $SO(6)$ case, allowing for more efficient dephasing of the contributions from different energy eigenstates. In the SU(2) case the dimension of the Krylov space is 65 for the BH states and the $\lambda=1$ VBS state, while only being $35$ for the $\lambda=0$ VBS state. Still
the expectation that the complexity of the black hole state should be
significantly larger than for an integrable valence bond state 
does appear as a qualitative feature of the plot. Taking the time average of the Krylov complexity, as was done for
this particular model in~\cite{Kristjansen:2025xqo}, smoothens the curves but also has a tendency of suppressing
the characteristic peak of the Krylov complexity in the chaotic case.

\subsection{Thermal properties \label{SU2thermal}}
For $SU(2)$ the group integral giving the emptiness formation probability can be evaluated exactly and gives~\cite{Kristjansen:2025xqo}
\begin{equation}
 \left\langle P(n)\right\rangle=\frac{(L-n)!(L/2)!}{L!(L/2-n)!}=\frac{C_{L/2}^n}{C_{L}^n}\,.
\end{equation}
This result can be understood combinatorially as follows. The binomial coefficient $C_{L}^n$ counts the number of ways
of picking $n$ spins out of $L$, whereas $C_{L/2}^n$ counts the number of ways to pick $n$ spins out of the $L/2$ spins
which are pointing upwards. Their ratio gives the emptiness formation probability in the infinite temperature ensemble.
In the thermodynamic limit given by~(\ref{thermolimit}) and (\ref{expEFT})
one finds
\begin{equation}\label{func-f}
 f(x)=x\ln 2+\left(\frac{1}{2}-x\right)\ln(1-2x)-(1-x)\ln(1-x).
\end{equation}
For comparison with the $SO(6)$ case it is instructive to re-derive this formula by a saddle point approximation to the integral in eqn.\ (\ref{groupInt-EFT}) which is exponential in $L$ and $n$. The saddle-point condition is a matrix equation difficult to solve directly, but it is natural to assume that the solution is a diagonal matrix. Then,
\begin{equation}\label{simplifiedintsu2}
 \left\langle P(n)\right\rangle\sim \frac{1}{Z}\int_{G}^{}d\theta \,
 \,{\rm e}\,^{in\theta }(2\cos\theta )^{L-n},
\end{equation}
with exponential accuracy. The normalization factor $Z$ is the same integral evaluated at $n=0$. The latter reaches a saddle at $\theta =0$, and we can simply set $Z\sim 2^L$, with the same exponential accuracy.

For $n\neq 0$, we get a non-trivial saddle-point equation:
\begin{equation}
 in-(L-n)\tan\theta =0.
\end{equation}
The saddle-point is complex and can be written as
\begin{equation}
 \,{\rm e}\,^{i\theta }=\sqrt{1-2x}\,,\qquad x=\frac{n}{L}\,.
\end{equation}
Substituting this back into (\ref{simplifiedintsu2}) we recover  (\ref{expEFT}) and (\ref{func-f}).

As for the $SO(6)$ case we can compute the expectation value of the energy density of the $SU(2)$ spin chain at infinite temperature as
\begin{equation}\label{EinfTSU}
e_{ T=\infty} = \frac{\mbox{Tr}\,  h_{i,i+1} }{4}=0.
\end{equation}
Numerically, we find that the energy density of the black hole state is smaller than at infinite temperature. In the infinite-temperature ensemble the energy density approaches zero at $L\rightarrow\infty$, while for the black-hole state extrapolation from $L=2,\ldots,44$ gives
\begin{equation}
e_{BH} \approx -\frac{3}{4}\,,  
\end{equation}
to within 1\%.
Again  for comparison, we give below the minimum energy density of the chain, $e_{min}$, obtained for the anti-ferromagnetic ground state 
as well as the maximum energy density, $e_{max}$~\cite{Hulthen:1938}
\begin{equation}
e_{min}=1- 4\log 2\approx -1.77, \hspace{0.5cm} e_{max}=1.    
\end{equation}
Unlike for the $SO(6)$ case we are not
able to provide an analytical bound  for the energy density, again because the individual contributions to overlaps are
not all positive.

\begin{figure}[h]
\vspace*{0.6cm}
 \centerline{\includegraphics[width=9.0cm]{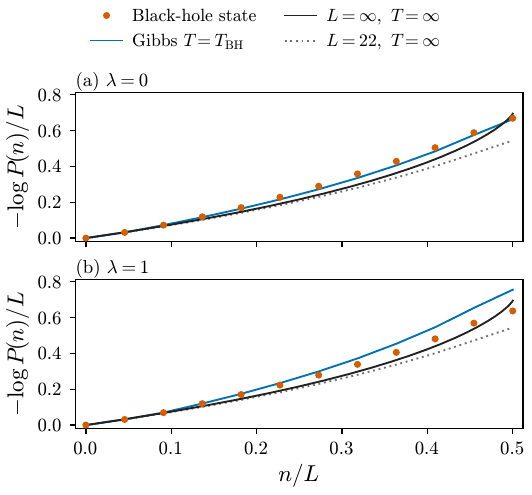}}
\caption{\label{fig:thermalfitSU(2)} \small  Upper panel: 
The emptiness formation probability (EFP)
computed in the diagonal ensemble for $L=22$ (orange circles) and in the infinite temperature ensemble for respectively $L=22$
(dashed curve) and  $L\rightarrow \infty$ (solid black curve). The solid blue curve shows the EFP
 computed in the
thermal ensemble given by the temperature extracted from 
the numerically determined  energy density $T_{\rm BH}=9.773$. The finite L and Gibbs
curves were computed in the black hole symmetry sector.
 Lower panel: The same quantities for a chaotic version of the $SU(2)$ spin chain defined in eqn.~(\ref{SU2lambda}) and $T_{\rm BH}=9.476$.}
 \end{figure}

In figure~\ref{fig:thermalfitSU(2)} we show the expectation value of the emptiness formation probability computed in the diagonal ensemble for $L = 22$ (orange circles) and in the infinite temperature ensemble for respectively $L = 22$
(dashed curve)
and $L\rightarrow \infty$ (solid black curve) as given by eqns. (\ref{expEFT})
and (\ref{func-f}). Furthermore, we show the same quantity computed in the thermal ensemble given by the temperature extracted from the average energy density (solid blue
curve).
For comparison we show the same plot for a chaotic
version of the $SU(2)$ spin chain with the Hamiltonian given in eqn.~(\ref{SU2lambda}).
 By the mean 
adjacent-gap ratio test \cite{OganesyanHuse2007,AtasEtAl2013} this Hamiltonian is chaotic for the parameters used for the plot, cf.\ Appendix~\ref{inttest}.

As in the $SO(6)$ case we notice that in both figures all curves nearly coincide for small values of $n/L$, where the emptiness 
formation probability can be regarded as a local observable
and the eigenstate thermalization hypothesis is expected
to be applicable. 
Somewhat surprisingly, it appears  that the EFP computed in the diagonal ensemble is better approximated by its Gibbs ensemble counterpart in the integrable case than in the chaotic case. 
Qualitatively, there does not seem to be a big difference between
the two plots in other aspects.

\begin{figure}[h]
 \centerline{\includegraphics[width=9.0cm]{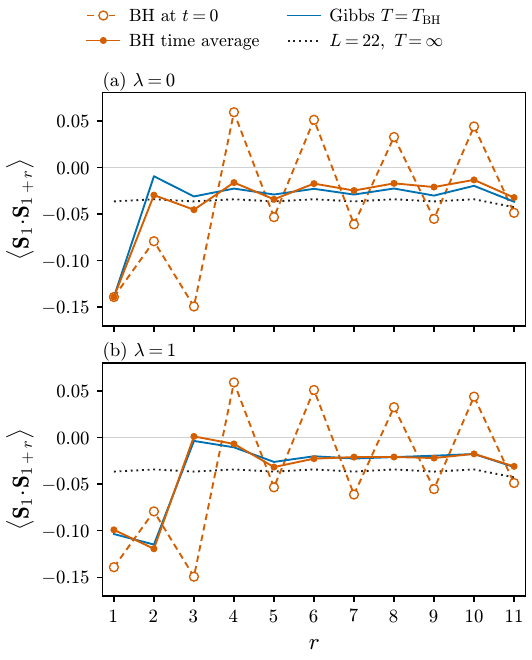}}
\caption{\label{ThermalizationSU2} \small The spin-spin correlation function at zero and infinite time for the $SU(2)$ black hole state with $L=22$ and the same quantity computed in the infinite temperature and the Gibbs ensemble. Upper panel: integrable case.
Lower panel: chaotic case.}
 \end{figure}

To further assess the thermalization properties of the black hole state, we turn to the spin-spin correlation functions and compare their initial values and infinite-time averages with the corresponding thermal predictions. As before, we consider both the infinite-temperature ensemble and the Gibbs ensemble at the temperature fixed by the energy density of the initial state. The results for the integrable and chaotic Hamiltonians are presented in figure~\ref{ThermalizationSU2}.

 The initial spin-spin correlations differ substantially from the predictions of both the energy-matched Gibbs ensemble and the infinite-temperature ensemble. In contrast, the infinite-time averages exhibit significantly better agreement with the Gibbs ensemble predictions, indicative of thermalization. The agreement is less pronounced for the integrable Hamiltonian, possibly reflecting the influence of the additional conserved charges on these correlation functions. For the chaotic Hamiltonian, we furthermore find that the two thermal ensembles yield very similar results.

 The figures also allow us to assess the extent to which the spin-spin correlation functions exhibit the behaviour expected for the ground state of a conformal field theory with $c=1$. Ideally, a detailed analysis of their scaling behaviour could help identify a specific $c=1$ CFT underlying the black hole state. The expected scaling of
 the spin-spin correlation function for the ground state of a $c=1$ CFT takes the form~\cite{Barzykin:1998ww,Lukyanov:2002al}
\begin{equation}\label{ssscaling}
\langle {\bm {s_1}}\cdot {\bm s_{1+r}}\rangle =  A\, (-1)^r \,
\frac{\left[\log \left(d_L(r)/d_0\right)\right]^{\gamma}}{d_L(r)^{\eta}}+ B \,d_L(r)^{-\nu},
\end{equation}
with $d_L(r)$ the chord length, 
\begin{equation}
d_L{(r)}= \frac{L}{\pi} \sin \left( \frac{\pi r}{L}\right),
\end{equation}
and with $d_0$ a non-universal constant. 
For the ground state of the anti-ferromagnetic Heisenberg spin chain
$\eta=1$, $\nu =2$ and $\gamma=1/2$~\cite{Affleck:1989,Barzykin:1998ww,Lukyanov:2002al}.
The scaling behaviour expected from eqn.~(\ref{ssscaling}) is not clearly reproduced by our data, primarily due to deviations at short distances.

\section{Conclusion and Outlook \label{Conclusion}}

Motivated by the desire to understand, in the language of the integrable spin chain underlying AdS/CFT, the duality between thermal ${\cal N}=4$ SYM on $\mathbb{R}^3 \times S^1_\beta$ and black branes in $AdS_5 \times S^5$~\cite{Witten:1998zw,Gubser:1998nz}, we were led to introduce a class of spin-chain boundary states that we dubbed black hole states. These boundary states provide a way of organizing all thermal one-point functions of scalar operators collectively instead of addressing them one by one. More precisely, the overlap between the black hole state and a spin chain eigenstate gives the thermal one-point function of the operator represented by the eigenstate, so far at the leading weak coupling order.

In accordance with the inherent chaotic behavior of black holes~\cite{Sekino:2008he,Maldacena:2015waa}, the black hole state is not integrable in the sense of~\cite{Ghoshal:1993tm,deLeeuw:2015hxa,Piroli:2017sei} and thus one cannot expect a closed expression for the one-point functions to exist. But as individual thermal one-point functions can already probe the black hole interior~\cite{Grinberg:2020fdj,David:2023}, it is tempting to ask what additional geometric information might be encoded in the collective entanglement structure of these data. Notably, we discovered that the R\'{e}nyi entropy of the black hole state has a phase transition from linear scaling for small values of the R\'{e}nyi index, $\alpha$, to at most logarithmic scaling for large values of $\alpha$. Determining the precise value of alpha at the critical point as well as the precise scaling behavior at criticality constitute important tasks that lay beyond the capability of our current methods. It would likewise be interesting to understand the origin of the conformal signatures observed for the $SU(2)$ black hole state.  The emergence of such signatures is particularly intriguing given that we are dealing with a special excited-state wavefunction rather than a state in the low-energy sector of the spin chain.

Another important open question is whether the entanglement entropy studied here can be given an interpretation from a holographic perspective. Unlike the entanglement entropy conventionally considered in the context of the AdS/CFT correspondence \cite{Ryu:2006bv,Lewkowycz:2013nqa}, the present version of entanglement entropy is associated with a bipartition of the constituents of a composite operator rather than with a spatial bipartition of the boundary field theory. In this connection, it is interesting to recall some attempts to associate entanglement between internal degrees of freedom of the boundary theory with geometric quantities in the bulk \cite{Karch:2015vra,Das:2022}. 

The black hole states in themselves exhibit certain thermal features, but their evolution under the spin-chain Hamiltonian leads to more evident thermal behaviour for the spin-spin correlation function, particularly in the absence of integrability. From a holographic perspective, it would be interesting to understand whether these properties bear any relation to the thermalization and scrambling of microscopic degrees of freedom in gravitational systems~\cite{Balasubramanian:2011,
Sekino:2008he,Shenker:2014cwa}.

Independently of their potential holographic interpretation, the black hole states studied here constitute an interesting class of quantum many-body states. Their explicit construction provides a novel setting in which to investigate the interplay between algebraic structure, entanglement and thermal properties in quantum spin chains.

Finally, it would be interesting to understand if twisting the Gibbs ensemble by some discrete symmetry can produce integrable one-point functions. One may draw inspiration from $\mathcal{N}=4$ SYM on $\mathbb{RP}^4$ which on its own right is not integrable \cite{Caetano:2022mus}, while additional twist with charge conjugation restores integrability \cite{Caetano:2026jee}. One possible candidate is the Gibbs ensemble  defined by the density matrix (\ref{ChDen}).

\vspace*{0.3cm}

\begin{acknowledgments}
We would like to thank P.\ Caputa, B.\ Creed, G.\ Policastro, E.\ Tonni and ChatGPT for interesting discussions. 
CK was supported by Villum Fonden via the Villum Investigator grant 73742. KZ was supported by VR grant 2021-04578. 
\end{acknowledgments}
\vspace*{0.2cm}

\appendix

\section{Temperley-Lieb algebra and numerical implementation\label{sec:implementation}}
In this appendix we review some aspects of the Temperley-Lieb algebra, discuss their relation to the Black Hole states, and their use in the numerical calculation of the spectrum of the reduced density matrix. We focus on the half chain $n=\ell=L/2$ $SO(6)$ BH state. The $SU(2)$ case is broadly similar, except for the signs mentioned earlier. We note that Temperley–Lieb algebras and their representation theory have recently attracted renewed attention in the context of quantum integrability~\cite{Corcoran:2024eeh,Blakeney:2025ext,deLeeuw:2026qiy}, including applications to the spectral problem of superconformal quiver theories~\cite{Klabbers:2026pld}. Interestingly, Temperley–Lieb representation theory has also been found to play a role in the gravity 
description of holographic entanglement spectra~\cite{Akers:2022zxr}.
For a more complete introduction to the Temperley-Lieb algebra, see \cite{ridout2014standard}. 

The Temperley-Lieb algebra (TL algebra) $TL_n(\delta)$ is generated by a set of local operators $\{e_1, e_2, ..., e_{n-1}\}$ obeying the following relations:
\begin{eqnarray}
    e_i^2&=&\delta e_i, \\
    e_i e_{i\pm 1}e_i &=&e_i, \\
    e_ie_j &=& e_je_i \,\,\,\text{ for }\,\,\,\abs{i-j}>1.
\end{eqnarray}
Note the following two properties: The TL algebra is non-abelian, however generators acting on sites separated by at least two steps commute. A generator $e_i$ is idempotent up to a constant.
The Temperley-Lieb algebra can be defined graphically as follows: Consider a box, with $n$ points at the top and $n$ points at the bottom. Call the top points $1, 2, ..., n$ and call the bottom points $2n, 2n-1, ..., n+1$. A Temperley-Lieb diagram, $D_i$, is a planar diagram with $n$ lines between the points. 
To satisfy the algebraic relations a product needs to be introduced. Graphically the multiplication between two diagrams $D_1D_2$ is formed by putting $D_1$ on top of $D_2$ such that the bottom points of $D_1$ line up with the top of $D_2$, for example: \vspace*{0.3cm}\\
\resizebox{\columnwidth}{!}{%
    \begin{tikzpicture}[tl picture,x=0.46cm,y=0.46cm]
    \TLgenerator{5}{2}{1.6}
    \node[tl label] at (3,-0.6) {$D_1$};
    \node[tl label] at (6.2,0.8) {$\cdot$};
    \begin{scope}[shift={(6.4,0)}]
      \TLgenerator{5}{3}{1.6}
      \node[tl label] at (3,-0.6) {$D_2$};
    \end{scope}
    \node[tl label] at (12.5,0.8) {$=$};
    \begin{scope}[shift={(13.4,-0.8)}]
      \TLgenerator{5}{3}{1.6}
      \begin{scope}[shift={(0,1.6)}]\TLgenerator{5}{2}{1.6}\end{scope}
      \TLseam{5}{1.6}
    \end{scope}
    \node[tl label] at (20.3,0.8) {$=$};
    \begin{scope}[shift={(21.1,0)}]
      \TLframe{5}{1.6}
      \TLdown{2}{3}{1.6}\TLup{3}{4}{0}
      \TLthrough{1}{1}{1.6}\TLthrough{4}{2}{1.6}\TLthrough{5}{5}{1.6}
      \node[tl label] at (3,-0.6) {$D_1D_2$};
    \end{scope}
    \end{tikzpicture}
}\vspace*{0.3cm}\\
Such products can also produce closed loops. Each loop multiplies the diagram by $\delta$ such that the result of the multiplication is $D_1D_2=\delta^{\#\text{circles}}D_{\text{non-circ}}$, see figure \ref{fig:composing}. 
This product is closed, associative, and it reproduces the defining relations of the Temperley-Lieb algebra.
To see how, consider the following subset of diagrams, $B_i$: \vspace*{0.2cm} \\
\begin{tikzpicture}[tl picture,x=0.47cm,y=0.47cm]
    \TLidentity{5}{1.8}
    \node[tl label] at (3,-0.65) {$I$};
    \begin{scope}[shift={(6.5,0)}]
      \TLgenerator{5}{1}{1.8}
      \node[tl label] at (3,-0.65) {$B_1$};
    \end{scope}
    \begin{scope}[shift={(13,0)}]
      \TLgenerator{5}{2}{1.8}
      \node[tl note,above] at (2,1.8) {$i$};
      \node[tl note,above] at (3,1.8) {$i+1$};
      \node[tl label] at (3,-0.65) {$B_i$};
    \end{scope}
  \end{tikzpicture} \vspace*{0.2cm}\\
These diagrams can generate every other diagram.
These diagrams clearly obey the Temperley-Lieb relations: \\
\resizebox{\columnwidth}{!}{%
\begin{tikzpicture}[tl picture,x=0.50cm,y=0.50cm]
    \begin{scope}[shift={(1,0)}]
      \TLframe{2}{3.2}
      \TLdown{1}{2}{3.2}\TLup{1}{2}{0}
      \TLup[tl highlight]{1}{2}{1.6}\TLdown[tl highlight]{1}{2}{1.6}
      \draw[tl seam] (0.5,1.6) -- (2.5,1.6);\TLdots{2}{1.6}
    \end{scope}
    \node[tl label] at (5.2,1.6) {$=\;\delta$};
    \begin{scope}[shift={(6.5,0.8)}]\TLgenerator{2}{1}{1.6}\end{scope}
    \node[tl label,anchor=west] at (11.0,1.6) {$e_i^2=\delta e_i$};

    \begin{scope}[shift={(0.5,-6.0)}]
      \TLgenerator{3}{1}{1.6}
      \begin{scope}[shift={(0,1.6)}]\TLgenerator{3}{2}{1.6}\end{scope}
      \begin{scope}[shift={(0,3.2)}]\TLgenerator{3}{1}{1.6}\end{scope}
      \TLseam{3}{1.6}\TLseam{3}{3.2}
    \end{scope}
    \node[tl label] at (5.2,-3.6) {$=$};
    \begin{scope}[shift={(6.0,-4.4)}]\TLgenerator{3}{1}{1.6}\end{scope}
    \node[tl label,anchor=west] at (11.0,-3.6) {$e_ie_{i+1}e_i=e_i$};

    \begin{scope}[shift={(0,-10.7)}]
      \TLgenerator{4}{3}{1.6}
      \begin{scope}[shift={(0,1.6)}]\TLgenerator{4}{1}{1.6}\end{scope}
      \TLseam{4}{1.6}
    \end{scope}
    \node[tl label] at (5.2,-9.1) {$=$};
    \begin{scope}[shift={(5.5,-10.7)}]
      \TLgenerator{4}{1}{1.6}
      \begin{scope}[shift={(0,1.6)}]\TLgenerator{4}{3}{1.6}\end{scope}
      \TLseam{4}{1.6}
    \end{scope}
    \node[tl label,anchor=west] at (11.0,-9.1)
      {$e_ie_j=e_je_i,\quad |i-j|>1$};
  \end{tikzpicture}%
  }\vspace*{0.3cm}\\

This is the graphical picture of the TL algebra. The dimension of the TL algebra is given by the Catalan number
\begin{equation}
    \dim TL_n(\delta)=C_n=\frac{1}{n+1} \binom{2n}{n}\sim \frac{4^n}{\sqrt{\pi}n^{3/2}} \text{ as }n\to \infty.
\end{equation}

We can now consider the representation theory of this algebra. For generic values of $\delta$ the TL algebra is semi-simple. The irreducible representations of the algebra are given in terms of link states. Link states are connected graphically to halves of TL diagrams. 
Let $k$ be the number of free lines, referred to as through-lines in a link state. Notice that since a pair always needs two points, $k$ is restricted to $k=n, n-2, ...$. 
Consider how an element of the TL algebra will act on these link states. The product is defined graphically in the same manner as the product between TL diagrams. See the following example: \vspace*{0.4cm}\\
\resizebox{\columnwidth}{!}{%
  \begin{tikzpicture}[tl picture,x=0.48cm,y=0.48cm]
    \TLgenerator{5}{2}{1.8}
    \node[tl label] at (3,-0.7) {$B_2$};
    \node[tl label] at (6.2,0.9) {$\cdot$};
    \begin{scope}[shift={(6.5,1.15)}]
      \TLlink{5}{1/2}{3,4,5}{0}
      \node[tl label] at (3,-1.85) {$|a\rangle\in W_{5,3}$};
    \end{scope}
    \node[tl label] at (12.7,0.9) {$=$};
    \begin{scope}[shift={(13.3,0.1)}]
      \TLgenerator{5}{2}{1.8}\TLlink{5}{1/2}{3,4,5}{0}
      \TLseam{5}{0}
      \node[tl label] at (3,-1.85) {};
    \end{scope}
    \draw[tl arrow] (19.5,0.9) -- (20.7,0.9);
    \begin{scope}[shift={(21.1,1.15)}]
      \TLlink{5}{2/3}{1,4,5}{0}
      \node[tl label] at (3,-1.85) {$|b\rangle=B_2|a\rangle$};
    \end{scope}
  \end{tikzpicture}%
  }\\
  
The number of through-lines under the diagrammatic product can decrease but not increase, as every surviving through-line comes from a through-line of the input link state. 

We now have all the necessary machinery to describe the irreducible representations. Let $V_n$ be the space of all link states and $V^{\leq k}_n$ the space of all link states with less than or equal to k through-lines, then $W_{n, k}=V_n^{\leq k}/V_n^{\leq k-2}$. For generic $\delta$ (including $\delta=6$ and $\delta=2$) these $W_{n, k}$ are irreducible representations. Within each $W_{n, k}$ the number of through-lines, $k$, is fixed. Any action that reduces $k$ gives zero in this space.
The dimensions of these representations are
\begin{equation}
    \dim W_{n, k}=\binom{n}{\frac{n-k}{2}}-\binom{n}{\frac{n-k}{2}-1}.
\end{equation}
This is significantly smaller than the dimensions of the full TL algebra, concretely 
\begin{equation}
    \dim TL_n=\sum_d (\dim W_{n, d})^2.
\end{equation}
The numerical method exploits this by diagonalizing in each irreducible representation instead of the full density matrix.

With the basic Temperley-Lieb structure now introduced we can consider its application. The states have TL structure by the same folding as considered earlier in section \ref{EESO6}.
%

This folding permutes columns of $\psi$, while the density matrix is invariant.
The elements of the TL algebra are contraction operators 
\begin{equation}
    e_i=I_{1, ..., i-1}\otimes \sum_{a, b=1}^6 \ket{aa}\bra{bb} \otimes I_{i+2, ..., L}.
\end{equation}
The $SU(2)$ spin chain has a different contraction operator.

Now the BH operator can be written as a sum over all TL diagrams. Specifically 
\begin{equation}
    M_n=\sum D,\hspace{0.5cm} U_{n, k}= \sum_{a\in B_{n, k}}a,
\end{equation}
where $B_{n, k}$ is a basis for $W_{n, k}$. The reduced density matrix of our BH state is 
\begin{equation}
    \rho=MM^\dagger/\Tr (MM^\dagger).
\end{equation}
Let us refer to a reflected link state as $a^\ast$. It is clear that 
\begin{equation}
    M_n=\sum_k U_{n, k}U_{n, k}^\ast=I+\sum_{k<n}U_{n, k}U_{n, k}^\ast.
\end{equation}
We collect the matrices $U_{n, k}$ for different values of $k$ into the larger $C_n=[U_{n, n-2}, U_{n, n-4}, ...]$ such that 
\begin{equation}
    M_n=I+C_nC_n^\dagger.
\end{equation}
We should note that $M_n \geq I$ since $\bra{\psi}(M_n-I)\ket{\psi}=\abs{C_n^\dagger \ket{\psi}}^2 \geq 0$. Therefore $M_n$ is Hermitian, and all its eigenvalues are at least 1. Let us call each eigenvalue for M, $v_i$. Then the eigenvalues of the density matrix are $\frac{v_i^2}{Z_n}$.

To get the full spectrum from the spectra of the irreducible representations one must consider their degeneracies. 
Consider the states annihilated by all $e_i$. The set of these can be found by the Jones-Wenzl projector \cite{morrison2015formulajoneswenzlprojections}. 
We can write in block diagonal form 
\begin{equation}
    M_n=\oplus_k \mathcal{M}_{n, k}\otimes I_{m_k},
\end{equation}
where $m_k$ is the dimension of the subspace of vectors that are annihilated by $e_i$. From this we see that there are $m_k$ copies of every eigenvalue in the $k$-sector. Therefore $\sum_k m_k \dim(W_{n, k})=\delta^n$. The degeneracies, $m_k$, are given by the recursion relation 
\begin{equation}
    m_0=1,\hspace{0.5cm} m_1=\delta,\hspace{0.5cm} m_{k+1}=\delta m_k-m_{k-1}.
\end{equation}
For $\delta=6$ this gives $m_k=
\frac{(3+2\sqrt{2})^{k+1}-(3-2\sqrt{2})^{k+1}}
{4\sqrt{2}}
$. For $\delta=2$ it gives $m_k=k+1$. This difference might explain why the spectral properties of the $SO(6)$ BH state differ from those of the $SU(2)$ BH state in figure \ref{spectrumfit}.

The main idea behind the numerical method is to find the spectrum of $\mathcal{M}_{n, k}$ instead of $M_n$. Naively the size of the density matrix one would need to diagonalize is $6^{20}$ at $L=40$. Using the TL irreducible representations the largest matrix, from $W_{20, 4}$, is of size $48450$. This decrease makes the calculation feasible. The numerical algorithm further exploits reflection symmetry and diagram factorization to cut it down by another factor of $\sim5$, bringing the largest matrix we diagonalize to the size $9232$. All calculations are exact. For reproduction the Python implementation is available at \cite{BHCode}.

\section{The mean adjacent-gap ratio test \label{inttest}}
The mean adjacent-gap ratio test is a widely used numerical diagnostic for distinguishing quantum integrability from quantum chaos. It is particularly convenient for finite-dimensional quantum many-body systems, such as spin chains. It requires as input the ordered energy eigenvalues of the Hamiltonian,
\begin{equation}
    E_1 \leq E_2 \leq \cdots \leq E_N.
\end{equation}
From these one computes  the consecutive level spacings
\begin{equation}
    \delta_n = E_{n+1} - E_n.
\end{equation}
The adjacent-gap ratio is then defined by
\begin{equation}
    r_n = \frac{\min(\delta_n,\delta_{n+1})}
               {\max(\delta_n,\delta_{n+1})},
\end{equation}
\vspace*{3pt}

\noindent
which takes values in the interval $[0,1]$.
The quantity of interest is its spectral average,
\begin{equation}
    \langle r \rangle
    = \frac{1}{N-2}\sum_{n=1}^{N-2} r_n.
\end{equation}
Integrable systems  are 
expected to obey Poisson statistics which is characterized by
$\langle r\rangle \approx 0.386$. The $SU(2)$ and the $SO(6)$
spin chain are known to be Bethe ansatz integrable at specific
points in their parameter spaces whereas away from these points one
expects a gradual transition to a chaotic regime characterized by the
statistics of the Gaussian Orthogonal Ensemble for which $\langle r\rangle\approx 0.536$. 
To apply the test, one must first resolve the symmetries
of the Hamiltonian in order to eliminate symmetry-induced
degeneracies and avoid the superposition of independent
spectra. Since we restrict ourselves to the singlet sector
of the global symmetry group, only a few discrete
symmetries remain to be resolved, notably translation
and parity. We resolve these symmetries in the calculation. Furthermore, in practice, it is advantageous
to restrict the analysis to the central $80\%$ of the
spectrum in order to suppress spectral edge effects.

\begin{figure}[t]
\vspace*{0.6cm}
 \centerline{\includegraphics[width=9.0cm]{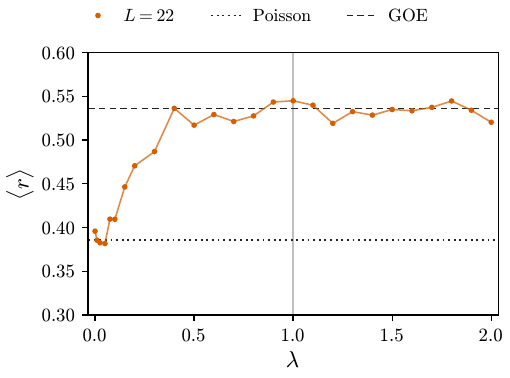}}
\caption{\label{ChaosSU2} \small The mean adjacent-gap ratio for the $SU(2)$ spin chain for $L=22$ and $\lambda\in [0,2]$.}
 \end{figure}

\begin{figure}[t]
\vspace*{0.6cm}
\centerline{\includegraphics[width=9.0cm]{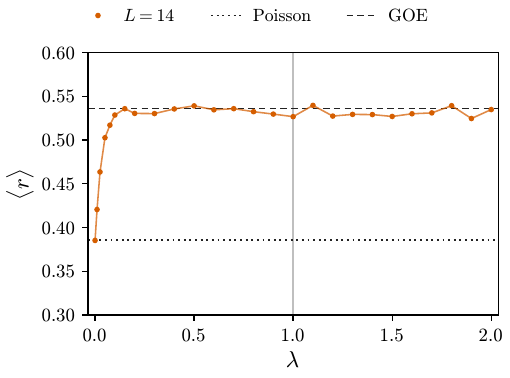}}
\caption{\label{ChaosSO6} \small The mean adjacent-gap ratio for the $SO(6)$ spin chain for $L=14$ and $\lambda\in [0,2]$. }
 \end{figure}

The onset of quantum chaos in next-to-nearest neighbor as well 
as more long-range deformations of the $SU(2)$ spin chain
appearing in the context of the AdS/CFT correspondence
was recently investigated in \cite{McLoughlin:2022jyt,Caputa:2026hvh},
exactly by means of the mean
adjacent-gap ratio. In these papers it was found that the specific long-range coupling at which the transition to
chaos takes place depends on the system size. Whenever we
state that we consider a model in its chaotic regime we base
our statement on an adjacent-gap ratio test carried out for
the model at the specific size considered. As examples we show in
figure~\ref{ChaosSU2}
the result of carrying out the adjacent-gap ratio
test for the perturbed $SU(2)$ spin chain, given by the
Hamiltonian~(\ref{SU2lambda}) with $L=22$. Similarly
figure~\ref{ChaosSO6} shows the adjacent-gap ratio test applied
to the perturbed $SO(6)$ chain defined in~(\ref{SO6lambda}) with
$L=14$. We note that the chaotic nature of $\lambda=1$ is true for all lengths considered in this paper.


\bibliography{refs-thermal}

\end{document}